\documentclass[letterpaper]{article} 

    \usepackage[T1]{fontenc} 

    \usepackage{geometry} 
    \usepackage{setspace} 

    \usepackage[style = chem-acs]{biblatex} 
    \usepackage{graphicx} 
    \usepackage{float} 
        \newfloat{scheme}{htbp}{los} 
        \floatname{scheme}{Scheme} 
        \floatname{chart}{Chart} 
        \newfloat{graph}{htbp}{loh} 

    \usepackage{siunitx}
        \DeclareSIUnit{\angstrom}{\textup{\AA}}
        \DeclareSIUnit{\calorie}{cal}
        \DeclareSIUnit{\atmosphere}{atm}
    \usepackage{xspace}
    \usepackage{amsmath}
    \usepackage{hyperref}
    \usepackage[capitalize, noabbrev]{cleveref}
    \usepackage{caption} 

    \usepackage{tocloft}
        \cftsetindents{section}{0em}{2.5em}
        \cftsetindents{subsection}{1em}{3.5em}
    \usepackage{multirow}
    \usepackage{rotating}
    \usepackage{pdflscape}
    \usepackage{afterpage}

    \usepackage{glossaries-extra}
    \setabbreviationstyle{long-short}
    \setabbreviationstyle[symbol]{long-only-short-only}

    \glsdisablehyper
        \newabbreviation{afd}{AFD}{4,4'-aminophenyl disulfide}
        \newabbreviation{ant}{ANT}{affine network theory}
        \newabbreviation{ber}{BER}{bond exchange reaction}
        \newabbreviation{cg}{CG}{coarse-grained}
        \newabbreviation{cte}{CTE}{linear coefficient of thermal expansion}
        \newabbreviation{dds}{DDS}{4,4'-diaminodiphenyl sulfone}
        \newabbreviation{dft}{DFT}{density functional theory}
        \newabbreviation{dgeba}{DGEBA}{diglycidyl ether of bisphenol A}
        \newabbreviation{dma}{DMA}{dynamic mechanical analysis}
        \newabbreviation{ffv}{FFV}{fractional free volume}
        \newabbreviation{kww}{KWW}{Kohlrausch-Williams-Watts}
        \newabbreviation{mc}{MC}{Monte Carlo}
        \newabbreviation{md}{MD}{molecular dynamics}
        \newabbreviation{msd}{MSD}{mean squared displacement}
        \newabbreviation{oaps}{OAPS}{octa(aminophenyl) silsesquioxane}
        \newabbreviation{ops}{OPS}{octa(phenyl) silsesquioxane}
        \newabbreviation{pals}{PALS}{positron annihilation lifetime spectroscopy}
        \newabbreviation{pcff}{PCFF}{polymer consistent force field}
        \newabbreviation{pnt}{PNT}{phantom network theory}
        \newabbreviation{poss}{POSS}{polyoctahedral silsesquioxane}
        \newabbreviation{rdf}{RDF}{radial distribution function}
        \newabbreviation{reaxff}{ReaxFF}{reactive force field}
        \newabbreviation{rfr}{RFR}{regression fringe response}
        \newabbreviation{sisf}{SISF}{self-part of the intermediate scattering
function}

        \newabbreviation[category={symbol}]{csw}{\ensuremath{C_\text{sw} (t)}}{bond number autocorrelation function}
        \newabbreviation[category={symbol}]{tg}{\ensuremath{T_\text{g}}}{glass transition temperature}
        \newabbreviation[category={symbol}]{tv}{\ensuremath{T_\text{v}}}{topology freezing transition temperature}
        \newabbreviation[category={symbol}]{p1}{\ensuremath{P_\text{1} (t)}}{Legendre orientational order parameter}

    \newcommand*{\ptv}{\ensuremath{p_{T_\text{v}}}}
    \newcommand*{\dgafd}{\glsxtrshort{dgeba}/\allowbreak\glsxtrshort{afd}\xspace}
    \newcommand*{\dgdds}{\glsxtrshort{dgeba}/\allowbreak\glsxtrshort{dds}\xspace}
    \newcommand*{\dgafdoaps}{\glsxtrshort{dgeba}/\allowbreak\glsxtrshort{afd}-\allowbreak\glsxtrshort{oaps}\xspace}
    \newcommand*{\dgafdops}{\glsxtrshort{dgeba}/\allowbreak\glsxtrshort{afd}-\allowbreak\glsxtrshort{ops}\xspace}

    \usepackage{authblk} 
    \author[1,4]{Olivier Couture}
    \author[2]{Argyrios Karatrantos}
    \author[1]{Daniel F. Schmidt}
    \author[3]{Matthias Rupp}

    \affil[1]{Functional Polymeric and Particulate Materials Unit, Luxembourg Institute of Science and Technology (LIST), Esch-sur-Alzette, Luxembourg}
    \affil[2]{Intelligent Clean Energy Systems Unit, Luxembourg Institute of Science and Technology (LIST), Esch-sur-Alzette, Luxembourg}
    \affil[3]{Scientific Instrumentation and Process Technology Unit, Luxembourg Institute of Science and Technology (LIST), Esch-sur-Alzette, Luxembourg}
    \affil[4]{Department of Physics and Materials Science, University of Luxembourg, Esch-sur-Alzette, Luxembourg}

    \title{Atomistic Structure, Dynamics and Thermomechanical Properties of Vitrimer Nanocomposites}
    \date{*Emails: matthias.rupp@list.lu, olivier.couture@list.lu}

\begin{document}
\maketitle
\begin{abstract}
    Vitrimer nanocomposites as a class of polymeric materials have gained significant attention of late
    for their dynamic crosslinks and tunable mechanical properties.
    However, an atomistic explanation of how nanofillers impact the dynamics of vitrimers has not yet been reached.
    To investigate the atomistic impact of grafted and ungrafted nanofillers on vitrimers, we performed \glsxtrlong{md} simulations.
    We compare the structure and dynamics of a vitrimer and its nanocomposites with both grafted and ungrafted \glsxtrfull{poss} nanofillers with a thermoset control.
    Our results for the unfilled vitrimer and thermoset systems match experimental observations.
    We also find that the impact of \glsxtrshort{poss} functionalization on the structure and thermomechanical properties of the nanocomposites may be rationalized by considering the changes in free volume and the crosslink density.
    Our results show that \glsxtrfullpl{ber} and segmental dynamics are slowed by the inclusion of both ungrafted and grafted \glsxtrshort{poss}, with more significant effects in the latter case.
    Finally, comparisons with the vitrimer system without bond exchanges reveal that the \glspl{ber} have a major impact on the material's properties, along with the rigidity of its constituents.
    These results have implications for the design of vitrimer nanocomposites more broadly.
\end{abstract}

\glsresetall 

\section*{Introduction}

    Vitrimers are materials of interest in industrial applications due to their potential as alternatives classical thermosetting polymers that cannot be repaired, reshaped or recycled \cite{Sun2026a} due to the presence of permanent / irreversible crosslinks.
    While thermosets provide high levels of performance, their utility ends when the material fails or the associated component is no longer needed.
    Addressing this limitation is key to realizing increased sustainability and effective waste management \cite{Fortman2018} and has inspired significant interest in vitrimers as a result.
    The formation of vitrimer nanocomposites, in turn, provides an additional means of enhancing and tuning the properties via the structure, content, dispersion, and surface chemistry of the nanofiller \cite{Schenk2022}.
    However, there is still much that is not yet understood about the atomistic nature of vitrimers even in the absence of nanofillers, limiting their rational design.
    Atomistic \gls{md} simulation is a promising avenue for obtaining more information on the atomistic behavior of vitrimers \cite{Karatrantos2024, Li2024a, Holoman2026}.

    Vitrimers are associative covalent adaptable networks, that by definition, contain a significant fraction of dynamic covalent bonds, whose exchange relies on chemistries such as disulfide metathesis, transesterification or transamination, among the many that have been reported \cite{Zheng2021, Sun2026a}.
    The rate of exchange between the dynamic covalent bonds in a vitrimer exhibits an Arrhenian-like temperature dependence, as first shown by \textcite{Montarnal2011}.
    That temperature dependence results in the vitrimer behaving like a classical thermoset at lower temperatures, while exhibiting plastic flow at higher temperatures.
    This enables reshaping, recycling and self-healing upon heating without sacrificing the mechanical properties classical thermosets are known for under use conditions \cite{Yang2021}.
    This attractive combination of properties is generally not available in conventional polymer materials.
    The \gls{ber} dynamics of a vitrimer are experimentally characterized by characteristic stress relaxation times, typically obtained using a rheometer \cite{G.Ricarte2024}.
    Although some theories have emerged on the macroscopic \cite{Li2018,Meng2019,Meng2022,Cheng2026} and microscopic \cite{Ricarte2021,Yamawake2023} behaviors of vitrimers, little research has been done on an atomistically representative equivalent.
    \Gls{dgeba}/\gls{afd} (structures shown in \cref{fig:molecules}) has been the most studied vitrimer in atomistic \gls{md} simulations \cite{Karatrantos2024}, and thus will be the vitrimer matrix of interest for the rest of this paper.

    The inclusion of any nanofiller in a vitrimer matrix has impacts on the \gls{ber} dynamics and the relaxation mechanisms of the nanocomposite \cite{Schenk2022}.
    \textcite{Hajiali2021} showed that the grafting of \gls{poss} to vitrimer matrix resulted in a reduction in the rate of stress relaxation.
    \textcite{Legrand2016} observed similar effects upon the addition of ungrafted silica nanoparticles to a vitrimer matrix as well.
    On the other hand, they also demonstrated that functionalization of the nanoparticles with epoxy groups capable of participating in \glspl{ber} reduced the magnitude of this effect.
    More generally, it is usually observed that nanofillers that are grafted to the polymer matrix tend to produce local increases in crosslink density, thus increasing \gls{tg} \gls{tg} and reducing mobility \cite{Nagendiran2010}.
    In contrast, nanofillers not grafted to or strongly interacting with the polymer matrix can act as plasticizers, resulting in an increase of the free volume and a decrease in the \gls{tg} of the nanocomposite \cite{Qin2021}.

    One such nanofiller of interest is the \gls{poss}, given its potential for producing optically transparent coating, flame-retardant nanocomposites with relevance to aerospace applications \cite{Chen2025}.
    \Gls{poss} has also shown the capacity to increase degradation temperature and Young's modulus \cite{Phillips2004}.
    Because of its easily varied chemical functionality and small size (cage diameter $\approx$ \qty{5.27}{\angstrom}), \gls{poss} is easily represented in atomistic \gls{md} as well, without need for a coarse-grained model.
    \Gls{oaps} and \gls{ops} (structures shown in \cref{fig:molecules}) were chosen for their similar structure and commercial availability with the goal of studying the difference between grafted and ungrafted nanofillers, respectively.
    No study to the best of our knowledge has shown the impact of grafted and ungrafted \gls{poss} on \gls{ber} dynamics in a vitrimer matrix.

    The simulation of vitrimers is a promising approach to developing this understanding.
    However, modeling exchangeable bonds in a vitrimer network is a considerable challenge for the simulation of the material.
    The reversibility of these bonds must be temperature dependent and produce a dynamic network allowing mechanical relaxation.
    To accomplish this, \glspl{ber} have been widely modeled in \gls{cg} simulations, using methods such as the acceptance rate based on energy difference \cite{Rao2023} in \gls{mc} simulations and the three-body potential \cite{Ciarella2018} in \gls{md} simulations.
    The considerable amount of work on the \gls{cg} simulations of vitrimers has enabled important insights regarding the physics of vitrimers and \glspl{ber} \cite{Karatrantos2024}.
    However, \gls{cg} simulations rarely offer quantitative predictions of macroscopic properties or model details on the atomic level, limiting the rational design of vitrimers.
    Thus, atomistic \gls{md} makes for a promising tool to proceed with the simulation of vitrimers and to further our understanding of these materials.
    Atomistic simulations have shown promise for the quantitative prediction of macroscopic properties of thermosets, development of novel theories and observation of macroscopically complex behaviors \cite{Li2015}.

    A few methods have been developed recently in order to simulate atomistic \glspl{ber} for vitrimers.
    One such method is to consider the \gls{ber} as a proximity-based heuristic topology change \cite{Yang2015,Singh2020}.
    This method has shown promising results for the vitrimer used in this study, \dgafd \cite{Singh2020,Park2020,Singh2024,Kuhzadmohammadi2025,Uyama2026,Li2026a}.
    The most versatile and accessible attempt \cite{Singh2020} at implementing this proximity-based heuristic topology change is based on the REACTER protocol \cite{REACTER}.
    The authors additionally incorporated a sigmoidal reaction probability dependent on temperature to better reproduce thermally activated bond exchange \cite{Singh2020}.
    Efforts have been also made to implement a \gls{mc} acceptance rate-like method in atomistic \gls{md} \cite{Wick2024} and to adapt the Accelerated \gls{reaxff} framework for vitrimer studies \cite{Kamble2022,Zheng2025b}.
    However, most of the atomistic vitrimer literature focuses on either methodology development \cite{Park2020,Singh2020,Wick2024,Zheng2025b,Li2026a} or prediction of properties \cite{Zheng2020,Kamble2022,Islam2024,Kuhzadmohammadi2025,Zheng2025,Yuan2026,Lee2026}, with relatively few reports \cite{Singh2024,Uyama2026,Xu2026} focused on understanding vitrimers and \glspl{ber} from an atomistic standpoint.

    To address this issue, we present \gls{md} simulations of \dgafdoaps and \dgafdops systems (structures and full names shown in \cref{fig:molecules}).
    We compare these simulations with that of a pure vitrimer (\dgafd) as well as two controls: a thermoset one (\dgdds) and the vitrimer system with \glspl{ber} disabled, the former being a material we can compare properties with, and the latter a hypothetical material meant to highlight the impact of \glspl{ber} on the simulation results.
    The \gls{dds} hardener is used as a conventional thermoset comparison to the \gls{afd} one, which helps highlight individually the impact of \glspl{ber} and hardener rigidity on the materials.
    We investigate both structural parameters and thermomechanical properties as well as provide comparisons with the experimental and atomistic simulation literature for the \dgafd and \dgdds systems.
    Finally, we examine the \gls{ber} and segmental dynamics of the \dgafd vitrimer and its nanocomposites from an atomistic perspective, complementing prior \gls{cg} simulations \cite{Wu2019,Zhao2023}.
    Taken together, our results generate new insights into how grafted and ungrafted nanofillers impact the \glspl{ber} of a model vitrimer, thus providing guidance on how to tune key properties of vitrimer nanocomposites.

\section*{Simulation Methods}

\begin{figure}
        \centering
        \includegraphics{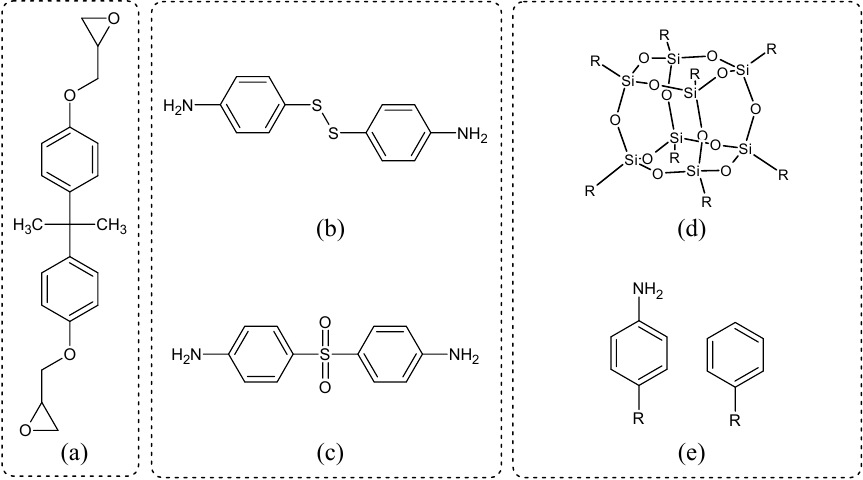}
        \caption{Molecular structures of
            (a) \glsxtrfull{dgeba},
            (b) \glsxtrfull{afd},
            (c) \glsxtrfull{dds},
            (d) \glsxtrfull{poss} cage,
            (e) Aminophenyl functionalization (\gls{oaps}),
            (f) Phenyl functionalization (\gls{ops}).
        }
        \label{fig:molecules}
    \end{figure}

    \Gls{md} simulations of \dgafd, \dgafdoaps, \dgafdops and \dgdds were realized (structures and full names are shown in \cref{fig:molecules}).
    The methodology shown here was inspired from \textcite{Singh2020}, with adjustments to accommodate the nanocomposite systems.
    First, systems composed of monomers were packed and equilibrated.
    Second, those systems were cured using the REACTER protocol and annealed.
    Flowcharts detailing these simulations steps are available in \cref{fig:method-1}.
    Finally, during production runs, \glspl{ber} were modeled using the REACTER protocol and an empirical probability of reaction.
    Production run simulations are presented when relevant in the next section; associated flowcharts are available in \cref{fig:method-2}.
    Simulation input files, custom Python scripts and data processing scripts were made available publicly (see Data availability Section).
    The LAMMPS classical \gls{md} code \cite{LAMMPS} and LUNAR toolkit \cite{LUNAR} were used to perform the simulations and apply the \gls{pcff} \cite{PCFF}, respectively.

    First, the four different systems were created by sparsely packing monomers in a cubic simulation box according to the stoichiometry shown in \cref{tab:composition}.
    Three such replicates were created for each system.
    The initial velocities of the systems were randomized, and after some simulation steps (see \cref{fig:method-1}) to create more dense systems, they were equilibrated at \qty{600}{\kelvin} and \qty{1}{\atmosphere} for \qty{10}{\nano\second}.

    \begin{table}
        \small
        \begin{center}
        \begin{tabular}{
            >{\centering}m{0.2\textwidth}
            >{\centering}m{0.1\textwidth}
            >{\centering}m{0.1\textwidth}
            >{\centering}m{0.1\textwidth}
            >{\centering}m{0.1\textwidth}
            >{\centering\arraybackslash}m{0.1\textwidth}
            }
            \hline
            System name & \gls{dgeba} & Hardener Type & Hardeners & \gls{poss} & Total atoms \\
            \hline
            \dgafd     & 752   & \glsxtrshort{afd} & 376 & -  & 47708 \\
            \dgafdoaps & 768   & \glsxtrshort{afd} & 320 & 16 & 48794 \\
            \dgafdops  & 672   & \glsxtrshort{afd} & 336 & 16 & 44334 \\
            \dgdds     & 736   & \glsxtrshort{dds} & 368 & -  & 47030 \\
            \hline
        \end{tabular}
        \end{center}
        \caption{System composition and number of molecules used in \gls{md} simulations.}
        \label{tab:composition}
    \end{table}

    Second, the curing was performed using the REACTER protocol \cite{REACTER,Gissinger2017} with the LAMMPS command \verb|fix bond/react|.
    This is a heuristic reaction procedure that enables topology changes within a classical \gls{md} simulation through user-defined pre- and post-reaction templates.
    The reaction templates used for curing are found in \namecrefs{fig:reaction-templates}~\ref{fig:reaction-templates}b and \ref{fig:reaction-templates}c.
    The cutoff distances implemented were \qty{3.5}{\angstrom} and \qty{5.5}{\angstrom}, for the first and second curing reactions, respectively.
    The curing simulations were carried out for \qty{10}{\nano\second} at \qty{600}{\kelvin} and \qty{1}{\atmosphere}.
    Snapshots with a conversion of \qty{90}{\percent} were selected for subsequent simulations.
    These snapshots were then annealed at \qty{1}{\atmosphere} for \num{40} steps of \qty{0.5}{\nano\second}, alternating between \qty{1}{\kelvin} and \qty{600}{\kelvin}.
    The temperature was then lowered to \qty{300}{\kelvin} for \qty{5}{\nano\second}, to let density converge.

    Finally, the disulfide \glsxtrlong{ber} of \gls{afd} were implemented using the REACTER protocol.
    The reaction template used is shown in \cref{fig:reaction-templates}a.
    The chosen reaction cutoff was \qty{4.12}{\angstrom}, which corresponds to twice the disulfide bond length in \gls{pcff} \cite{Singh2020}.

    The rate of \glspl{ber} in a vitrimer is dependent on temperature.
    One way of characterizing this dependence is through the definition of a so-called \gls{tv}, referred to as \gls{tv}.
    \Gls{tv} has been obtained experimentally by extrapolating an Arrhenian-like fit of characteristic stress relaxation times, to an equivalent viscosity of \qty{e12}{\pascal\second} \cite{Brutman2014}.
    While the nature of \gls{tv} is still debated \cite{Klingler2024,Gracia-Fernandez2026}, it is commonly understood as the temperature above which network rearrangement occurs through \glspl{ber} \cite{Brutman2014}.

    \textcite{Singh2020} accounted for this behavior by adding a constraint on the \gls{ber} in the form of a sigmoidal probability of reaction centered around \gls{tv}.
    This sigmoidal probability was added to empirically reproduce the evolution of the storage modulus of vitrimers as a function of temperature \cite{Zhou2019} and has been reused by several subsequent studies \cite{Singh2024,Islam2024,Yuan2026}.
    \textcite{Zheng2025b} instead developed an empirical function based on force parameters following an Arrhenian law.
    However, they show that for their chosen fitting parameters, the resulting probability of \gls{ber} occurring is also sigmoidal-like and appears to be centered near the experimental \gls{tv} \cite{Kamble2022}.
    Their implementation is only applicable for the \gls{reaxff} forcefield.

    The probability of reaction used in this paper is
    \begin{equation}
        \label{eq:ber_proba}
        p(T) = \frac{1}
        {
            \left[ \exp\left(
                - \frac{\ptv} {2w\left(1-\ptv\right)} (T-\gls{tv})
                - \ln\left( \frac{\ptv} {1-\ptv} \right)
            \right) + 1 \right]
        }
    \end{equation}
    where, $w=\qty{20}{\K}$ controls the width transition from the unreactive to the reactive state, $\ptv=\num{0.9}$ is the probability of reaction at \gls{tv}, and $\gls{tv}=\qty{372}{\K}$ \cite{RuizDeLuzuriaga2016-correction,Azcune2021,RuizDeLuzuriaga2022,Tsai2020}.
    This equation is, however, modified from \citeauthor{Singh2020}'s implementation \cite{Singh2020} to better mimic the behavior it was intended to reproduce since the transition around \gls{tv} was considered to be too abrupt.
    Additional discussions concerning this modification and the choice of parameters are available in \cref{si:prob-reaction}.
    The goal of this method is neither to prove nor disprove the existence of \gls{tv}, but to use a heuristic approach based on the empirical information that has been gathered concerning this phenomenon.

    For all simulations, a cutoff of \qty{12}{\angstrom} was used for both the van der Waals and Coulombic interactions.
    Long-range Coulombic interactions were solved using a particle-particle-particle-mesh (PPPM) \cite{PPPM} with an accuracy of \qty{1e-4}{\kilo\joule\per\mole}.
    The temperature and pressure were controlled by the Nose-Hoover thermostat and barostat, respectively.
    The temperature and pressure damping parameters were \num{100} and \qty{1000}{\femto\second}, respectively.
    The barostat was applied isotropically.
    The equations of motions were integrated using the Verlet algorithm.
    Timesteps of \qty{1}{\femto\second} and either \qty{0.25}{\femto\second} or \qty{0.5}{\femto\second} were used for the resin only and \gls{poss} nanocomposites systems, respectively.
    Periodic boundary conditions were applied in all directions.
    Molecular structures of \gls{dgeba}, \glsxtrshort{afd}, \glsxtrshort{dds}, \glsxtrshort{oaps} and \glsxtrshort{ops} as well as the reaction templates were generated using the Avogadro 2 software \cite{Avogadro}.
    Structures were then converted, typed, merged and packed using the LUNAR toolkit \cite{LUNAR}.
    LAMMPS dump files were visualized using the OVITO software \cite{OVITO}.

\section*{Results and Discussion}

    We present simulations of grafted \dgafdoaps as well as ungrafted \dgafdops and compare them with the pure vitrimer (\dgafd) and with two controls: a conventional thermoset control (\dgdds) and the pure vitrimer system with the \glspl{ber} disabled.
    We begin by investigating structural properties and comparing them with simulations and experiments in the literature to ensure the validity of the structures generated.
    We then compare the thermal and mechanical properties from our simulations with those reported in the literature.
    Finally, we study the \gls{ber} and segmental dynamics of the vitrimeric systems as well as the impact of grafted and ungrafted \gls{poss} nanofillers.
    For the simulations of the pure vitrimer with the disulfide \glspl{ber} disabled, the \verb|fix bond/react| command from the REACTER protocol was not included in the simulation.
    Results presented in bar charts are also given as tables in \cref{si:data}.

    \subsection*{Structure}

        We investigate crosslink density, density, dispersion of nanofillers and \glspl{rdf} as means of comparing materials and validating the methodology used to create the systems.

        \subsubsection*{Crosslink Density}

            The structure of a network is typically determined by the structure of its constituents and the extent of reaction, which, taken together, lead to the crosslink density.
            In simulation studies \cite{Park2020,Singh2020,Islam2024,Kuhzadmohammadi2025,Xu2026}, only the extent of reaction is typically considered using the level of conversion — that is, the ratio of curing reactions that have occurred to the total number of curing reactions possible.
            However, experimental studies typically focus on crosslink density rather than level of conversion when establishing structure-properties relations.

\begin{figure}
                \includegraphics{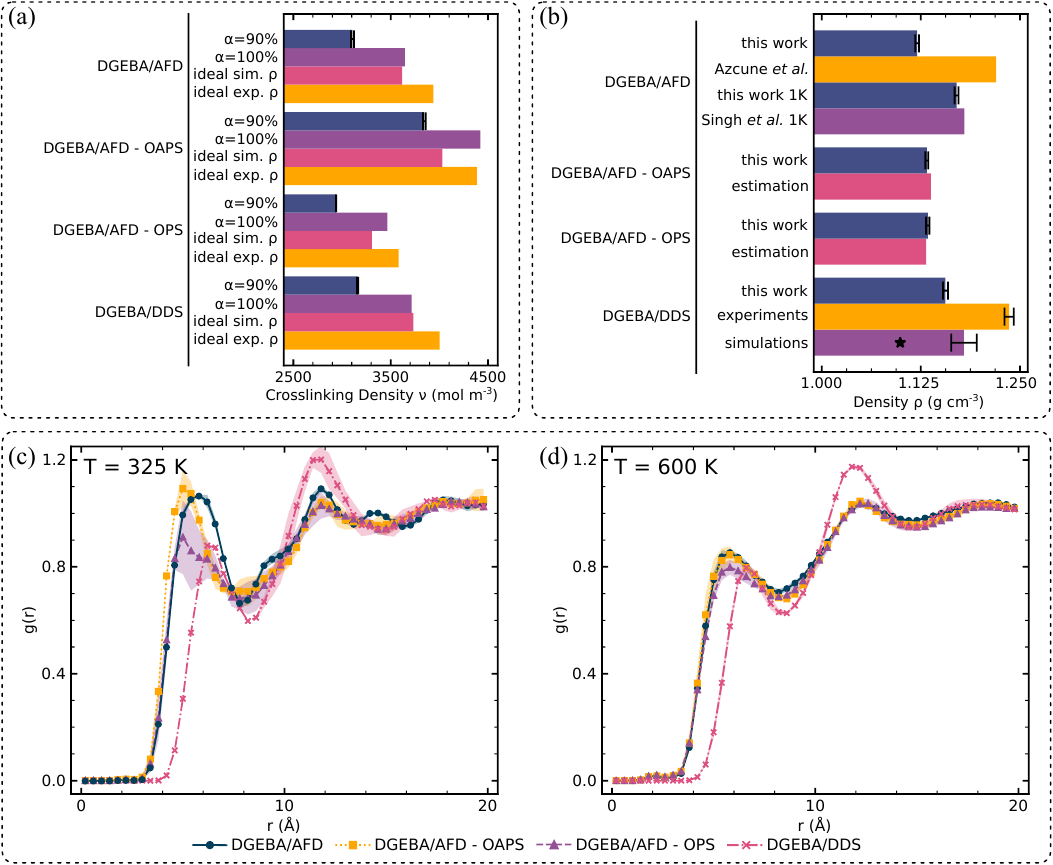}
                \begin{minipage}{3.5in}
                    \includegraphics{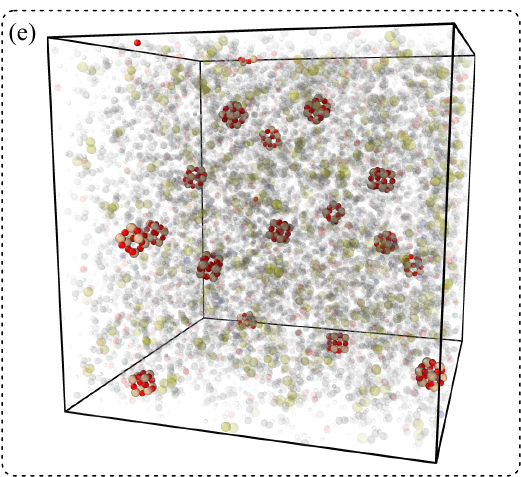}
                \end{minipage}
                \hfill
                \begin{minipage}{3.5in}
                    \caption{Structure factors. Shown are
                        (a) crosslink densities at \qty{90}{\percent} and \qty{100}{\percent} conversion ($\alpha$) and comparisons with ideal networks using both our simulated densities and experimental densities.
                        (b) Densities and comparison with simulation and experimental literature.
                            Unless specified, temperature is \qty{300}{\kelvin}.
                        (c) \Glsxtrlongpl{rdf} $g(r)$ for all systems at \qty{325}{\kelvin} and
                        (d) \qty{600}{\kelvin}.
                        (e) Snapshot of a \dgafdoaps system.
                            The opacity of atoms not part of \gls{poss} cage was lowered to highlight the dispersion of \gls{poss} nanofillers.
                        Error bars on results and shaded regions are standard deviations over the three replicates.
                        Error bars on the literature values are standard deviations of the average values calculated from selected references, with outliers as stars.
                        See main text for references.
                    }
                    \label{fig:structure}
                \end{minipage}
            \end{figure}

            Crosslink density is defined as the concentration of elastically effective network chains and is commonly estimated by swelling or \gls{dma} experiment \cite{Rubinstein2003}.
            It has been defined in \gls{md} simulations \cite{Thebault2025} as
            \begin{equation}
                \nu = \frac{n_\text{eff}}{N_\text{A} V}
            \end{equation}
            where $n_\text{eff}$ is the number of elastically effective chains, $N_\text{A}$ is Avogadro's number and $V$ is the equilibrated volume of the system after annealing.
            A crosslink is considered as elastically effective when it connects two branch points in the network.
            Details on our decision algorithm, as well as the calculations of crosslink density for ideal networks, based solely on network topology and the molar mass of network strands, are available in \cref{si:crosslink_density}.
            The crosslink densities of ideal networks were calculated using the simulated densities reported in \cref{fig:structure}b and the reported experimental densities \cite{Azcune2021,Min1993,Zhao2024a}.
            The curing simulations were carried out for \qty{10}{\nano\second} at \qty{600}{\kelvin} and \qty{1}{\atmosphere}.

            All systems achieve a conversion of at least \qty{90}{\percent} (shown in \cref{fig:curing_si}), which is consistent with the simulation literature \cite{Park2020,Singh2020,Singh2024,Kuhzadmohammadi2025,Uyama2026}.
            Snapshots at this level of conversion were chosen for all subsequent simulations.
            While the experimental literature typically assumes conversion to be \qty{100}{\percent}, this is not computationally feasible with our methodology and resources.
            Indeed, as shown in \cref{fig:curing_si}, the simulation time required to achieve such a level of conversion would be on the order of a microsecond.
            Crosslink densities calculated at \qty{90}{\percent} and a hypothetical \qty{100}{\percent} conversion are shown in \cref{fig:structure}a and are compared with the crosslink density of ideal networks.
            Overall, the crosslink density increases significantly between \qty{90}{\percent} and \qty{100}{\percent} conversion.

            The addition of \gls{oaps} also increases the crosslink density, which is expected since the nanofiller is grafted to the vitrimer matrix, thus increasing the number of elastically effective chains locally.
            On the other hand, the addition of \gls{ops} decreases the crosslink density.
            This is also expected since an ungrafted nanofiller “dilutes” the existing elastically effective chains without contributing to their number.
            Finally, the crosslink density of \dgdds is slightly higher than that of \dgafd, which is explained by the higher density of this network (shown in \cref{fig:structure}b).

            The crosslink densities calculated at \qty{100}{\percent} conversion match well either the crosslink densities of ideal networks calculated using our simulated densities or those using experimental densities from the literature.
            The crosslink densities of ideal networks calculated using experimental densities are slightly higher, which is consistent with the underestimated density values from our simulations.
            We chose here to not compare with crosslink densities estimated from \gls{dma} experiments
            since such values are uncertain given the challenges of accurately relating the rubbery modulus to the crosslink density in highly crosslinked networks (see \cref{si:crosslink_density} for details).
            We infer from these results
            that the network structures of our simulated systems are consistent with simulations and experiments as reported in the literature.

        \subsubsection*{Density}

            Density is a critical property in \gls{md} since it allows for direct comparisons with both experimental and simulation literature.
            Moreover, atomistic \gls{md} forcefields have been benchmarked for accuracy based on density prediction \cite{Sun1998,Xiang2025}.

            To obtain the density of the different systems, they were annealed after the curing simulation, then equilibrated at \qty{300}{\kelvin} and \qty{1}{\atmosphere} for \qty{5}{\nano\second}, as mentioned in the Simulation methods Section.
            The densities converged in the last \qty{0.5}{\nano\second} and, were averaged over this time window.
            Estimations were calculated for the nanocomposite systems using a weighted average of our density for \dgafd and reported densities from materials suppliers (\gls{oaps}: \href{https://www.alfa-chemistry.com/product/octa-aminophenyl-t8-silsesquioxane-cas-518359-82-5-809.html}{Alfa}, \gls{ops}: \href{https://en.chemfish.com/product/15085.html}{Chemfish}).

            In general, the obtained densities match those in the simulation literature but are lower than experimentally reported values (\cref{fig:structure}b).
            Note that for \dgafd, we report results at both \qty{300}{\kelvin} and \qty{1}{\kelvin} in order to compare with both experimental measurements at \qty{300}{\kelvin} \cite{Azcune2021} and simulations reporting only data at \qty{1}{\kelvin} \cite{Singh2020}.

            The addition of \gls{poss} nanofillers increases our simulated densities for \dgafd.
            This is in good agreement with the estimations made from a weighted average of the \dgafd and \gls{poss} nanofiller densities.
            For \dgdds, while our simulated density is again lower than the experimental literature \cite{Min1993,Tucker2010,Zhao2024a}, it is only slightly below other densities reported in the simulation literature \cite{Tucker2010,Zhang2018,Ma2022} and above some reported values \cite{Zhao2024a}.

            We conclude that the packing of all systems is comparable with the simulation literature.
            While our densities are lower than those reported in the experimental literature, this is consistent with other simulation studies.
            \Gls{pcff} is also known to produce densities that are lower than those derived experimentally \cite{Sun1998}.

        \subsubsection*{Dispersion of POSS Nanofillers}

            The properties of polymer nanocomposites depend on the level of dispersion of nanofillers in the polymer matrix \cite{Supova2011}.
            In particular, nanofiller aggregations can significantly limit the level of properties enhancements in the resulting nanocomposite.
            For this reason, achieving high levels of nanofiller dispersion in the polymer matrix is generally viewed as essential for assessing the impact of nanofiller addition on nanocomposite properties.

            To measure the dispersion of \gls{poss} nanofillers, we extended the skewness-quadrat method \cite{Kim2007,Karnezis1998} to three dimensions; we refer to this approach as the skewness-voxel method.
            The skewness-quadrat method has been used to characterize the dispersion of nanofillers in polymers \cite{Kim2007, Adnan2019}.
            By analogy with this method, the skewness-voxel method first split the system into voxels of equal size.
            Each \gls{poss} cage was then attributed to a single voxel depending on the position of its center of mass.
            The skewness was finally obtained using
            \begin{equation}
                G_\text{1} = \frac{q}{(q-1)(q-2)}\sum_{i=1}^q \left(\frac{N_{qi}-N_q^\text{avg}}{N_q^\text{std}}\right)^3
            \end{equation}
            where $q$ is the total number of voxels, $N_{qi}$ is the number of nanofillers belonging to voxel $i$, $N_q^\text{avg}$ and $N_q^\text{std}$ are the average and standard deviation of the $N_q$ distribution.
            $\frac{q}{(q-1)(q-2)}$ is a scaling factor to obtain the Fisher-Pearson sample skewness.
            Here, each dimension of the simulation volume was split into thirds, resulting in a total of \num{27} voxels.
            Those were chosen to yield the same particle to quadrat size ratio reported elsewhere in the literature \cite{Kim2007}.
            The lengths of the simulated systems and voxels are given in \cref{tab:skewness-voxel}.
            Skewness-voxel values were calculated from simulations that were carried out for \qty{20}{\nano\second} at \qty{1}{\atmosphere} and at \qtyrange{325}{450}{\kelvin} in steps in \qty{25}{\kelvin}, \qty{500}{\kelvin} and \qty{600}{\kelvin}.
            During these simulations, disulfide \glspl{ber} were enabled using the REACTER protocol.
            Values were averaged over time, the three replicates, and temperatures.

            Skewness values are shown in \cref{tab:skewness-voxel}.
            Average skewness values are fairly low, indicating high levels of nanofiller dispersion.
            Although maximum skewness values are
            higher, they remain consistent with high levels of dispersion.
            The \dgafdops systems show a slightly higher skewness than the \dgafdoaps systems, but the differences are not statistically significant.
            Average and maximum skewness values, as well as the $N_q$ distribution, are reported as a function of voxel size in \cref{fig:skew_si}.

            \begin{table}
                \begin{center}
                \begin{tabular}{c c c c c}
                    \hline
                    System & Average $G_\text{1}$ & Maximum $G_\text{1}$ & System lengths ($\textup{\AA}$) & Voxel lengths ($\textup{\AA}$) \\
                    \hline
                    \dgafdoaps & 0.89$\pm$0.31 & 2.74 & 82.85 - 83.67 & 27.62 - 27.89 \\
                    \dgafdops  & 1.03$\pm$0.38 & 2.74 & 80.77 - 81.55 & 26.92 - 27.18 \\
                    \hline
                \end{tabular}
                \end{center}
                \caption{Skewness values obtained from the skewness-voxel method.
                Average values are averaged over time, the three replicates, and temperatures
                Errors shown are standard deviations over time, the three replicates, and temperatures.
                Maximum values correspond to the maximum $G_\text{1}$ measured across time, the three replicates, and temperatures.
                }
                \label{tab:skewness-voxel}
            \end{table}

            \textcite{Karnezis1998} reported skewness values between \num{0.32} and \num{1.04} for metal-matrix composites with filler concentrations of \qtyrange{10}{20}{vol. \percent}; \textcite{Kim2007} reported values between \num{3.9} and \num{52.7} for polymer-alumina composites with a nanofiller concentration of \qty{3}{wt \percent}.
            In our case, the skewness values are fairly low since the nanofillers are perfectly randomly spread inside the simulation cells initially.
            Equilibration does not change this, the result being that the system remains well dispersed following curing and annealing.

        \subsubsection*{Radial Distribution Functions}

            \Glsxtrfullpl{rdf} are a reliable tool to probe intermolecular distances in \gls{md} simulations \cite{Goharshadi2025}.
            They can also be related to experimental X-ray scattering data \cite{Goharshadi2025}.
            Here, we calculated the \gls{rdf} of the different systems to investigate their structure.

            The \gls{rdf} curves were calculated using different pair distances for \dgafd and \dgdds based systems.
            The pair distance considered was either the center of mass of disulfide bonds for \dgafd or the sulfur atoms for \dgdds based systems.
            This allowed probing inter-monomer distances rather than intra-monomer distances, which enables more relevant comparisons between \dgafd and \dgdds based systems.
            \Gls{rdf} curves were calculated during simulations that were carried out for \qty{20}{\nano\second} at \qty{1}{\atmosphere} and at \qtyrange{325}{450}{\kelvin} in steps in \qty{25}{\kelvin}, \qty{500}{\kelvin} and \qty{600}{\kelvin}.
            During those simulations, the disulfide \glspl{ber} were enabled using the REACTER protocol.
            The \gls{rdf} curves were averaged over time and the three replicates.

            For all systems, two peaks at $\sim$\qty{5}{\angstrom} and $\sim$\qty{12.5}{\angstrom} are observed in the low-temperature \glspl{rdf}, as shown in \cref{fig:structure}c.
            The shaded regions correspond to the standard deviation over time and the three replicates.
            The inclusion of \gls{oaps} in the vitrimer matrix results in a small shift in the first peak towards shorter distances.
            This is attributed to the higher density of the nanocomposite systems.
            On the other hand, the inclusion of \gls{ops} results in a similar shift of the first peak, as well as a significant decrease in the strength of the first peak compared to the other vitrimer systems.
            The \dgdds system also features a lower first peak, this time shifted to longer distances, and a stronger second peak, suggesting the ordering at longer range is stronger than in the \dgafd system.
            These changes in the
            \gls{rdf} of \dgdds can be understood as a sign of the \gls{dds} hardener's greater rigidity compared to the \gls{afd} hardener.
            Even so, at high temperatures, as shown in \cref{fig:structure}d, the \glspl{rdf} of all vitrimer systems overlap with only the differences in \dgdds retained.
            Additionally, \cref{fig:rdf_si}a showcases the \gls{rdf} curves of \dgafd using sulfur atoms, as a comparison to those calculated with the center of mass of disulfide bonds (shown in \cref{fig:rdf_si}b).
            Ignoring the intramolecular peak of the sulfur pairs \gls{rdf}, a similar trend as the disulfide pairs \gls{rdf}, although with broader peaks and confirms the use of the latter.
            The \gls{rdf} curves of \dgafd with \glspl{ber} disabled are given in \cref{fig:rdf_si}f.
            No significant change is noted compared to the system with \glspl{ber}.

            All systems show a gradual weakening of the first peak with increasing temperature (see also \cref{fig:rdf_si}).
            This is a known phenomenon of the \glspl{rdf}' dependence on temperature \cite{Goharshadi2025}, and is understood as thermal motion disrupting the local ordering of atoms.
            This temperature effect is very clear for \dgafd and \dgafdoaps but much less pronounced for \dgafdops and \dgdds.
            In the latter case, we attribute this effect to the greater rigidity of the \gls{dds} hardener compared to the \gls{afd} hardener, since it cannot be imputed to the lower mobility characteristic of the absence of \gls{ber} (see \namecrefs{fig:msd-summary} \ref{fig:msd-summary}a and \ref{fig:msd-summary}b).
            The decrease in the temperature effect noted for \dgafdops cannot be explained in this fashion, however, nor by differences in free volume (\cref{fig:thermomechanical}c).
            Instead, we attribute this effect to the ability of the \gls{ops} nanofillers to move through the network due to their significantly higher mobility (see \cref{fig:msd-poss}), even at low temperatures, and disrupt local ordering — something that would not be possible in the grafted nanocomposites.
            We nonetheless note that the \dgafdops system showed larger deviations across the three replicates for \gls{rdf} curves.

    \subsection*{Thermal and Mechanical Properties}
        The \glsxtrfull{tg}, \gls{ffv}, \gls{cte} and Young's modulus of the different systems are predicted and compared with the experimental and simulation literature.

        \subsubsection*{Glass Transition Temperature}

            The \glsxtrlong{tg} characterizes the transition from the glassy to the rubbery state in amorphous phases.
            A material's properties can change significantly when crossing \gls{tg}.
            Thus, calculations of \gls{tg} are realized to investigate the dynamics and properties of the different systems and to compare them with the literature.

            \gls{tg} values were calculated using a dilatometry-like protocol.
            The annealed systems were heated to \qty{600}{\kelvin} and equilibrated for \qty{4}{\nano\second} at \qty{1}{\atmosphere}.
            The systems were then cooled to \qty{200}{\kelvin} in \qty{20}{\kelvin} steps every \qty{2}{\nano\second}, resulting in a cooling rate of \qty{e10}{\kelvin\per\second}.
            The pressure was set to \qty{1}{\atmosphere} throughout the simulations.
            Disulfide \glspl{ber} were enabled using the REACTER protocol.
            The last \qty{0.5}{\nano\second} of each temperature step were used to average specific volume and temperature.
            \Gls{tg} was then defined as the temperature corresponding to the intersection* of the two linear fits of the specific volume data as a function of temperature in the glassy and rubbery regimes.
            In our case, temperatures below and above $\gls{tg}\pm\qty{70}{\kelvin}$ were used for the glassy and rubbery regimes, respectively \cite{Lyulin2005}.

\begin{figure}
                \centering
                \includegraphics{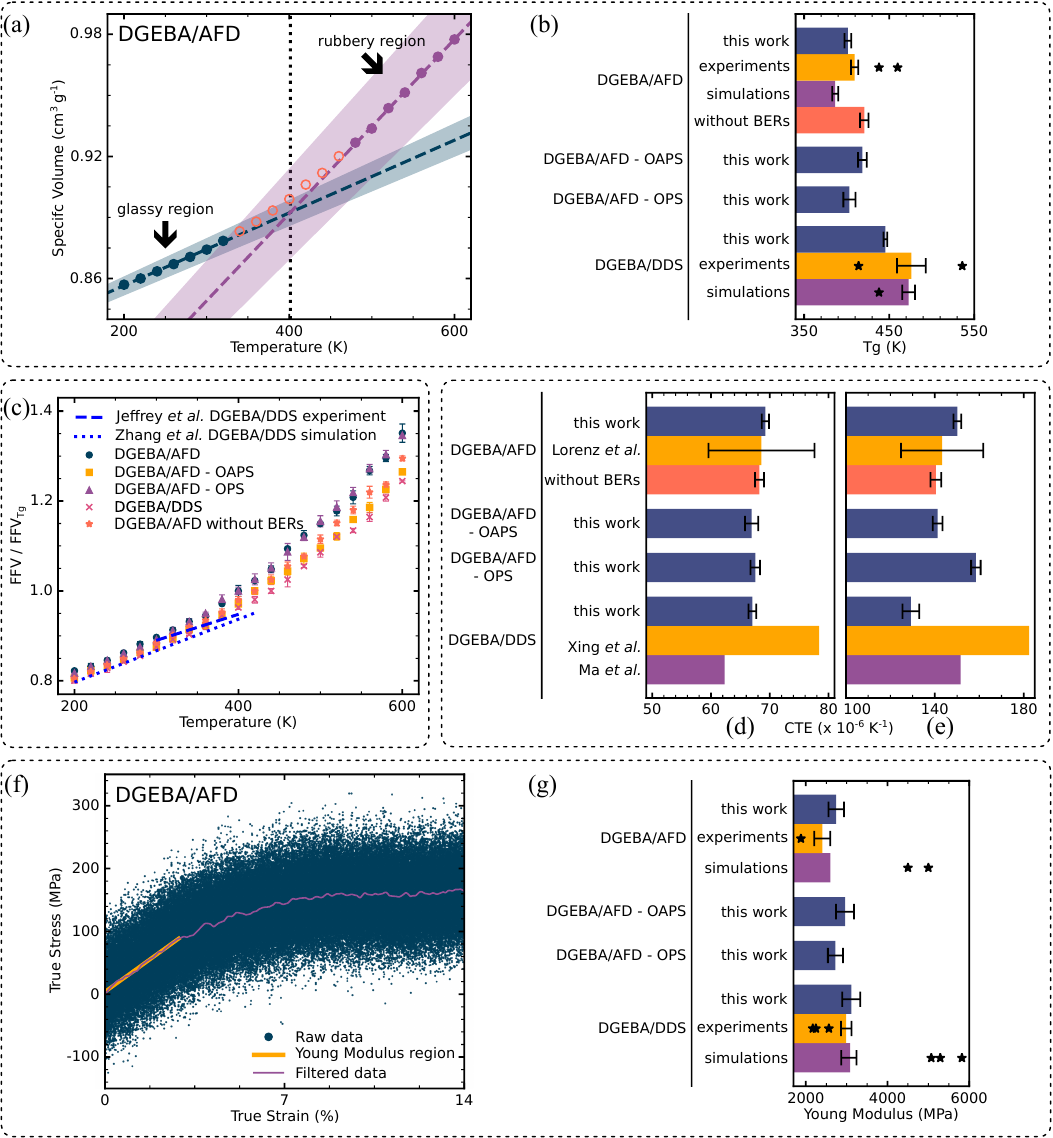}
                \captionsetup{width=7in}
                \caption{Thermomechanical Properties.
                    Shown are
                    (a) an example of dilatometry-like curve for \dgafd.
                        The glassy and rubbery regimes are identified, along with their linear fits and errors.
                        The calculated \gls{tg} is the black dotted line.
                        The glassy and rubbery regimes are defined as $\gls{tg}\pm\qty{70}{\kelvin}$.
                    (b) \Gls{tg} values and comparisons with the literature.
                    (c) Normalized \glsxtrlongpl{ffv} as a function of temperature.
                        The \gls{ffv} values are normalized by the \gls{ffv} at \gls{tg}.
                    \Glspl{cte} and comparison with the literature
                    (d) below \gls{tg} and
                    (e) above \gls{tg}.
                    (f) An example of a stress-strain curve for \dgafd generated via the \glsxtrlong{rfr} method.
                    (g) Young's modulus values and comparisons with the literature.
                    Error bars on results are standard deviations over the three replicates.
                    Error bars on the literature values are standard deviations of the average values calculated from selected references, with outliers as stars.
                    See main text for references.
                }
                \label{fig:thermomechanical}
            \end{figure}

            The dilatometry-like curve for \dgafd is shown in \cref{fig:thermomechanical}a and a comparison of the \gls{tg} values for all systems with the experimental and simulation literature is available in \cref{fig:thermomechanical}b.
            The dilatometry-like curves for all systems are available in \cref{fig:tg_dilato}.
            The \gls{tg} of \dgafdoaps is increased compared to \dgafd.
            This increase in \gls{tg} with the inclusion of \gls{oaps} nanofillers has also been observed for thermosets \cite{Nagendiran2010} and is generally the expected behavior with grafted nanofillers.
            On the other hand, the inclusion of \gls{ops} nanofillers did not produce a significant change in \gls{tg}.
            We might expect a small decrease in \gls{tg}, since \gls{ops} can behave like a plasticizer when added to thermosets \cite{Qin2021}.
            However, \gls{ops} content in our simulations may not have been sufficient to showcase this behavior, and such effects are likewise modulated by the strength of the interactions between the nanofiller and the matrix.
            Moreover, a significant increase in \gls{tg} is measured when disabling \glspl{ber} in the \dgafd system.
            We posit that the presence of \glspl{ber} at high temperatures allows better relaxation during cooling, resulting in heightened free volume (see \cref{fig:thermomechanical}c) and mobility (see \namecrefs{fig:msd-summary} \ref{fig:msd-summary}a and \ref{fig:msd-summary}b) and decreasing \gls{tg}.
            Finally, it is observed that \dgdds has a higher \gls{tg} than all the vitrimer systems, as expected given the greater rigidity of the \gls{dds} hardener compared to the \gls{afd} hardener.

            \Gls{tg} values of \dgafd are within the range of those reported in the experimental literature \cite{RuizDeLuzuriaga2016,Azcune2021,RuizDeLuzuriaga2022,Hao2023,Lorenz2024,Spini2025,Tsai2020}, in contrast with other simulation efforts reporting lower values \cite{Park2020,Kuhzadmohammadi2025}.
            \Gls{tg} values of \dgdds are slightly lower than the reported range of both experimental \cite{Jeffrey1994,Min1993,Tucker2010,White2002,Xing2018,Zhao2024a,Zhang2018,Xue2024,Simpson1995} and simulation literature \cite{Tucker2010,Zhao2024a,Zhang2018,Ma2022,Livraghi2023}, but overall comparable \footnotemark{}.
            \footnotetext{
                As an aside, it is worth highlighting the significant variations in experimental \gls{tg} values reported for \dgdds.
                This is likely due to the practical difficulties associated with the preparation of this system, given that the extremely high melting point of \gls{dds} (\qtyrange{175}{176}{\degreeCelsius}) necessitates its addition to epoxy resins as a solid powder, meaning the initial mixture in inherently inhomogeneous prior to curing.
                In contrast, the much lower melting point of \gls{afd} (\qtyrange{75}{77}{\degreeCelsius}) enables mixing with the epoxy resin in the liquid state prior to curing, favoring the generation of more homogeneous materials.
                }
            This is consistent with our lower densities for all systems (\cref{fig:structure}b), which would decrease \gls{tg}.
            This confirms that the dilatometry-like protocol reported here produces reasonable results.
            However, we note that this tendency is contrary to the usual trend in the atomistic \gls{md} literature \cite{Khare2018}, where predicted \gls{tg} values are typically higher than the reported experimental ones.
            This effect is known to be caused by the heightened cooling rate used by \gls{md} simulation methodologies, not allowing a complete relaxation of the polymer chains during cooling, thus increasing \gls{tg} values.
            Yet, this trend is not respected by the atomistic vitrimer literature \cite{Park2020,Kamble2022,Kuhzadmohammadi2025,Xu2026,Yuan2026} and is confirmed by our \gls{tg} prediction for \dgafd where \glspl{ber} are disabled.
            As mentioned previously, we attribute the decrease in \gls{tg} when enabling \glspl{ber} to better relaxation during cooling.
            We, thus, propose that \gls{ber} relaxation pathways and network reorganization bypass this incomplete relaxation effect.

        \subsubsection*{Fractional Free Volumes}

            The free volume of a polymer is the volume that is not occupied by atoms.
            The free volume determines how much mobility the atoms have and influences properties such as \gls{tg} and the Young's modulus of the polymer \cite{Jones2025}.
            In practice, the \glsxtrfull{ffv} is studied instead, since it allows comparison between systems with different absolute volumes.

            \Glspl{ffv} were calculated using the equilibrated structures obtained at the end of each temperature step of the dilatometry-like protocol described previously, using LUNAR's \verb|free_volume| module \cite{LUNAR}.
            The algorithm divided the simulated system into small voxels and inserted a probe at the center of each.
            If the probe did not overlap with any of the Lennard-Jones radii of the atoms, the voxel was considered as free volume.
            The \gls{ffv} was then defined as
            \begin{equation}
                \text{FFV} = \frac{\sum_i V_{\text{free},i}}{V}
            \end{equation}
            where $\sum_i V_{\text{free},i}$ is the volume sum of free voxels $i$ and $V$ is the volume of the system.
            A voxel and probe size of, respectively, \qty{0.10}{\angstrom} and \qty{0.11}{\angstrom} were used to obtain detailed absolute \gls{ffv} in the range of those reported in the simulation literature.
            \gls{ffv} values were then normalized by the \gls{ffv} at \gls{tg}, $\text{FFV}_\text{g}$, to better compare with literature references \cite{Jeffrey1994,Zhang2018}.
            To minimize the impact of noise in the \gls{ffv} data, the $\text{FFV}_\text{g}$ values from the aforementioned reports were derived from a linear fit of the \gls{ffv} as a function of $T-\gls{tg}$ rather than via single point measurements.
            More details on this fit are available in \cref{si:ffv}.

            The normalized \gls{ffv} results for all systems are found in \cref{fig:thermomechanical}c.
            Overall, a similar temperature dependence is observed as in the case of the specific volume (\cref{fig:thermomechanical}a).
            At low temperatures, little difference is observed between the various systems.
            With increasing temperature, the normalized \gls{ffv} of \dgafd increases more significantly.
            This effect is less pronounced in the case of \dgafdoaps, likely due to the grafted nanofillers limiting the free volume increase.
            In contrast, the inclusion of \gls{ops} nanofillers has no significant impact on the normalized free volume.
            The normalized \gls{ffv} values of \dgdds are the lowest.
            At low temperature, they are comparable to the vitrimer systems, but as temperature increases, the normalized \gls{ffv} increases much less significantly, which may be explained by the inability of the system to reorganize at higher temperatures.
            In this respect, the \dgafdoaps system behaves more similarly to the \dgdds system than to the other vitrimer systems.
            Similarly, disabling the \glspl{ber} in the \dgafd system decreases significantly the \gls{ffv} at higher temperatures.
            These results sit at a halfway point between the regime observed for \dgafd with \glspl{ber} and the regime observed for \dgdds, hinting that the flexibility and mobility of the network are both key factor for the free volume.
            Absolute \gls{ffv} values are reported in \cref{fig:ffv-abs}a.
            \Gls{ffv} values calculated with parameters
            chosen for comparability with \gls{pals} experiments (voxel and probe size of \num{0.25} and \qty{1.06}{\angstrom}, respectively \cite{Jeffrey1994,LUNAR}) are also reported in \cref{fig:ffv-abs}b.
            \Cref{si:ffv} discusses the challenges of comparing absolute \gls{ffv} values.

            The simulation literature \cite{Zhang2018} for \dgdds reports data in line with our normalized \gls{ffv} results.
            The experimental literature \cite{Jeffrey1994} for \dgdds displays similar trends, but with a less pronounced temperature dependence and greater uncertainties associated with the data.
            The trends in the \gls{tg} values can also be explained by the trends in the free volume data.
            A higher normalized \gls{ffv} indicates more volume where the atoms can move, increasing the network's mobility.
            This increase in free volume or mobility is expected to cause a decrease in \gls{tg}.

        \subsubsection*{Coefficients of Thermal Expansion}

            The \glsxtrfull{cte} measures the change in volume of a material with temperature.
            Amorphous polymers exhibit two regimes with different \glspl{cte}, one below and one above \gls{tg}, corresponding to the glassy and rubbery regimes, respectively.

            \gls{cte} values were calculated using \cite{Klingler2024}
            \begin{equation}
                \text{CTE} = \frac{1}{3V} \left(\frac{dV}{dT}\right)_P
                \label{eq:cte}
            \end{equation}
            where $V$ is the simulation cell volume and $\left(\frac{dV}{dT}\right)_P$ is the slope of the corresponding dilatometry curve.
            \glspl{cte} were calculated for both the glassy and the rubbery regimes, using the slopes in \cref{fig:tg_dilato} to find \gls{tg}.
            $V$ was defined as the average volume for that regime.

            The \gls{cte} values below and above \gls{tg} are shown in \namecrefs{fig:thermomechanical} \ref{fig:thermomechanical}d and e, respectively.
            For the glassy regime, all systems show fairly similar values.
            This is expected since the \gls{ffv} tendencies in the glassy regime are very similar for all systems.
            For the values in the rubbery regime, however, the various systems' \glspl{cte} are significantly different.
            \dgafdoaps shows a lower value than \dgafd, which is explained by a lower free volume and a higher crosslink density.
            On the other hand, the addition of \gls{ops} nanofillers increased the \gls{cte} values.
            This may be explained by the potential for ungrafted \gls{poss} to act as plasticizer, inducing increases in free volume \cite{Phillips2004} and steeper dilatometry slopes.
            We are not able, however, to confirm that \gls{ops} acts as a plasticizer in our simulations since no significant increase in free volume is observed.
            Finally, disabling the \glspl{ber} in the \dgafd system decreases the \gls{cte}, more significantly so in the rubbery region.
            This is, again, in line with the decrease in free volume observed for this simulation.

            The \gls{cte} values for \dgafd, both in the glassy and rubbery regimes, are consistent with the experimental literature \cite{Lorenz2024}.
            Values for \dgdds in the glassy regime are lower than those in the experimental literature \cite{Xing2018}, but closer than those reported in other simulation literature \cite{Ma2022}.
            In the rubbery regime, our measured \gls{cte} values for \dgdds are still significantly lower than in both the experimental \cite{Xing2018} and the simulation \cite{Ma2022} literature.
            While the reasons for this are not obvious, it is worth noting that, because the \gls{tg} of \dgdds is higher than for the other vitrimer systems, the fit used to derive \gls{cte} in the rubbery regime relies on only 5 data points instead of 7 for the vitrimer systems, potentially degrading the accuracy of this estimate.

        \subsubsection*{Young's Modulus}

            The Young's modulus is a mechanical property that characterizes the stiffness of a material in tension or compression.
            It is defined as the slope of the linear part of the stress-strain curve at low strain.
            It is a crucial mechanical property since it describes how much a material can reversibly resist tensile or compressive strain \cite{Rubinstein2003}.

            To calculate the Young's modulus, both the LAMMPS script and the \gls{rfr}-method of \textcite{RFR} were employed.
            A constant uniaxial strain was applied in the simulations.
            The strain rate and the maximum strain reached were \qty{2e-8}{\per\second} and \qty{15}{\percent}, respectively.
            The simulations were realized at \qty{300}{\kelvin} and the disulfide \glspl{ber} were enabled using the REACTER protocol.
            The \gls{rfr}-method featured a Butterworth low-pass filter \cite{Butterworth1930} in order to remove high frequency thermal noise from the stress-strain curve (\cref{fig:thermomechanical}f).
            The authors then implemented a fringe slope to identify the different regions of the stress-strain curve \cite{RFR}.
            By measuring the slope from a fixed bound to a moving one, the fringe response measures how the linearity of a region evolves.
            The \gls{rfr}-method then selected the region that maximized the fringe response as the Young's modulus.
            A minimal linear region of \qty{2.5}{\percent} strain was enforced, to reduce the effect of variations in the filtered data.
            The mean and standard deviation were calculated from three the three replicates and for each replicate, the Young's modulus was obtained by individual tests parallel to the x, y and z axes, resulting in a sample size of 9 per system.

            A representative stress-strain curve for \dgafd can be found in \cref{fig:thermomechanical}f.
            The raw data is extracted directly from the LAMMPS output file and the filtered data is obtained using the Butterworth low-pass filter.
            The Young's modulus region is the linear fit corresponding to the linear elastic region.
            A comparison of all systems with the literature is made in \cref{fig:thermomechanical}g.
            Although all systems studied show overlapping errors, general tendencies can still be observed.
            The \dgdds thermoset has a higher Young's modulus, as might be expected given the greater polarity of the amine hardener coupled with the association between cohesive energy density and glassy modulus in epoxy networks \cite{Morel1989}.
            The addition of \gls{oaps} nanofillers results in a small increase in the Young's modulus as well, which could be explained by the local increases in crosslink density, and was excepted, although with a heightened effect \cite{Cho2005}.
            In contrast, while the addition of \gls{ops} nanofillers did not result in any apparent increase, only a minor one was expected \cite{Wang2012}, as the ungrafted nanofiller does not offer new mechanisms for stress transfer and lowered the crosslink density.
            No significant change is observed for the Young's modulus of the \dgafd system with \glspl{ber} disabled (see \cref{tab:young_modulus}), which is expected since these simulations are fairly short and at low temperature, resulting in none or neglible network reorganization even with \glspl{ber} enabled.

            Finally, our results for unfilled \dgafd match the experimental literature \cite{RuizDeLuzuriaga2016,Hao2023,Tsai2020} as well as one simulation study \cite{Kuhzadmohammadi2025}, in contrast to the higher values reported in other simulations studies \cite{Singh2020,Uyama2026}.
            The same is true for our Young's modulus predictions for \dgdds, which are consistent with both the experimental \cite{Xue2024,Zhao2024a,Zhang2018} and simulation \cite{Zhao2024a,Livraghi2023} literature.
            Multiple experimental studies \cite{Min1993,Tucker2010,White2002} have reported values significantly lower, probably due to a lower crosslink density and, similarly to \dgafd, a number of simulation studies \cite{Tucker2010,Zhang2018,Ma2022} report unrealistically high values.
            We therefore conclude that the \gls{rfr}-method to calculate the Young's modulus produces realistic results for the studied systems.

    \subsection*{Dynamics}

        \Gls{ber} and segmental dynamics are studied for \dgafd as well as both nanocomposite systems, \dgafdoaps and \dgafdops.
        The \gls{ber} dynamics are investigated through the total number of \glspl{ber} during the simulations and the \gls{ber} lifetime is extracted using the \gls{csw} \gls{csw}.
        For segmental dynamics, we report the mobility using \glspl{msd} and extract the segmental lifetime using the \gls{p1} \gls{p1}.
        The \gls{ber} and segmental lifetimes for all vitrimeric systems are then compared through Arrhenian-like fits.

        \subsubsection*{Number of Bond Exchange Reactions}

            In order to quantify the dynamics of \glspl{ber}, we first examine the total number of \glspl{ber} events in a simulation as a function of temperature.

            The number of \gls{ber} events as a function of temperature was measured throughout the simulations and normalized by the number of disulfides present in each system.
            This normalization was added to allow better comparisons between systems independently of the exact number of \gls{afd} monomers contained therein.
            Simulations were carried out for \qty{20}{\nano\second} at \qty{1}{\atmosphere} and at \qtyrange{325}{450}{\kelvin} in steps in \qty{25}{\kelvin}, \qty{500}{\kelvin}, and \qty{600}{\kelvin}.
            During those simulations, the disulfide \glspl{ber} were enabled using the REACTER protocol.

\begin{figure}
                \centering
                \captionsetup{width=3.33in}
                \includegraphics{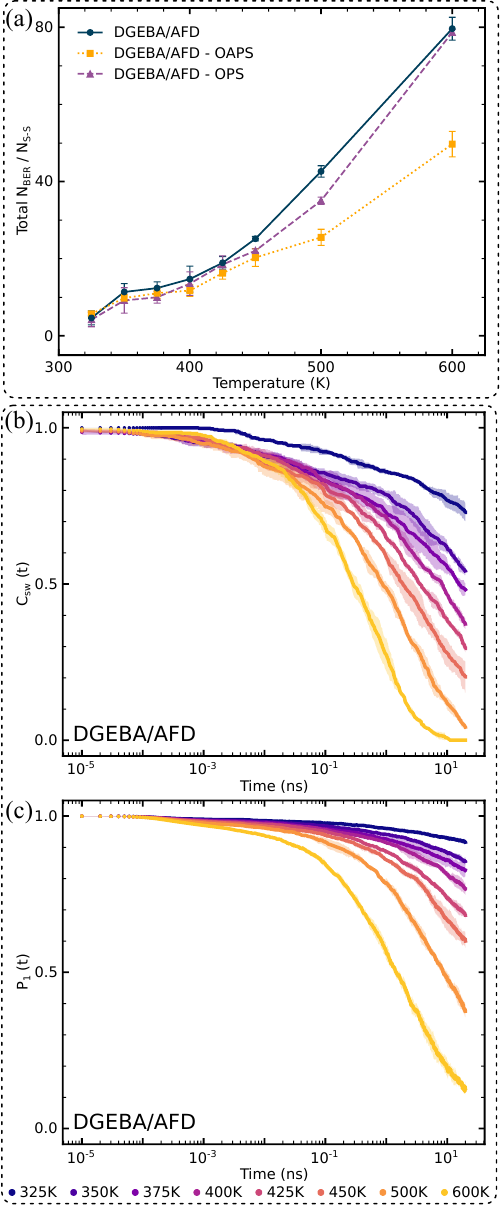}
                \caption{Dynamic factors.
                    Shown are
                    (a) total relative number of bond exchange events as a function of temperature for each system.
                    For \dgafd, examples of
                    (b) \glsxtrlong{csw} \gls{csw} and
                    (c) \glsxtrlong{p1} \gls{p1}.
                    Error bars and shaded regions are standard deviations over the three replicates.
                }
                \label{fig:dynamics}
            \end{figure}

            The normalized total numbers of \gls{ber} events for each system are reported in \cref{fig:dynamics}a and the cumulative numbers throughout the simulations are given in \cref{fig:ber_vs_time}.
            The number of \gls{ber} events increases non-linearly with temperature, supporting the use of an Arrhenian-like relationship to describe their dynamics.
            Moreover, although the numbers of \gls{ber} events are similar across systems at low temperatures, they differ significantly at higher temperatures.
            Indeed, at temperatures higher than \qty{450}{\kelvin} (significantly above \gls{tg}), the inclusion of \gls{oaps} nanofillers slows down the \glspl{ber}.
            Similar to the \gls{ffv} results, the presence of \gls{ops} nanofillers does not seem to impact the \glspl{ber} significantly.

            The normalized total number of \gls{ber} events is a qualitative indicator for how hard or easy it is for a system to reorganize itself.
            Thus, these results imply that reorganization through \glspl{ber} is significantly harder only with the inclusion of grafted \gls{oaps} nanofillers.
            However, the number of \gls{ber} events is methodology-dependent.
            To compare with different experiments from the experimental or the simulation literature, it may be more relevant to consider the \gls{ber} lifetime.

        \subsubsection*{Bond Exchange Reaction Dynamics}

            As \gls{ber} dynamics cannot be fully probed by considering the number of \gls{ber} events alone, they are additionally investigated using the \glsxtrlong{csw} \gls{csw} to account for \gls{ber} relaxation.
            \Gls{csw} may be understood as a measure of how many disulfide bonds have yet to exchange as a function of time, with \gls{ber} relaxation corresponding to its decorrelation.
            Thus, here \gls{ber} relaxation is defined as how quickly \glspl{ber} occur and reorganize the network, rather than the stress relaxation caused by \glspl{ber}.
            \Gls{csw} was initially developed to study H-bond formation \cite{Gowers2015}, but has recently been used in a number of coarse-grained vitrimer studies \cite{Wu2019,Zhao2023} and one atomistic study \cite{Xu2026} to probe the \gls{ber} lifetime.

            \Gls{csw} is defined as \cite{Zhao2023}
            \begin{equation}
                \gls{csw} =
                    \langle
                        N_\text{b}(t) \cdot N_\text{b}(t_\text{0})
                    \rangle
                \label{eq:bond_ac}
            \end{equation}
            where $N_\text{b}(t)$ is the number of disulfide bonds present at $t_\text{0}$ that exist at time $t$.
            The brackets are an average over the
            total number of disulfide bonds.
            More details are given on the implementation of \gls{csw} in \cref{si:csw}.
            The \gls{ber} lifetimes were extracted from the \gls{csw} curves by fitting the data using a \gls{kww} type stretched exponential decay function\cite{Zhao2023,Martins2023}
             \begin{equation}
                \gls{csw} =
                    \exp\left(-\left( \frac{t}{\tau_\text{sw}} \right)^{\beta_\text{sw}}\right)
            \end{equation}
            where $\tau_\text{sw}$ is the \gls{ber} lifetime and $\beta_\text{sw}$ is a stretching factor.
            Both $\tau_\text{sw}$ and $\beta_\text{sw}$ were used as fitting parameters.
            The average \gls{ber} lifetime $\tau_\text{sw, ave}$ can then be calculated as \cite{G.Ricarte2024}
            \begin{equation}
                \tau_\text{sw, ave} = \frac{\tau_\text{sw}}{\beta_\text{sw}}
                \Gamma \left( \frac{1}{\beta_\text{sw}} \right)
                \label{eq:tau_ave}
            \end{equation}
            where $\Gamma$ is the gamma function.
            The same simulations used to determine the number of \gls{ber} events as a function of time were used to measure \gls{csw} as well.

            The \gls{csw} curves of \dgafd as a function of time for all temperatures are available in \cref{fig:dynamics}b while those for the nanocomposite systems are available in \cref{fig:csw}.
            Overall, the \gls{csw} relaxation quickens with temperature, with complete relaxation observed at the highest temperature (\qty{600}{\kelvin}).
            This matches experimental observations regarding stress relaxation \cite{RuizDeLuzuriaga2016,Azcune2021,Hao2023} as well as what was observed regarding the number of \glspl{ber} as a function of time (\cref{fig:dynamics}a).
            The \gls{kww} fitting parameters $\tau_\text{sw}$ and $\beta_\text{sw}$ are given in \cref{fig:csw}d and the $\tau_\text{sw,ave}$ values are shown in \cref{fig:arrh}.
            The \gls{ber} lifetimes of both \dgafd and \dgafdops are similar, although a small increase is noted for the latter.
            In contrast, a significant increase in the \gls{ber} lifetime is observed when including \gls{oaps}.

            Additionally, $\beta_\text{sw}$ is observed to increase with temperature in all cases.
            This parameter is usually understood to indicate the breadth of the relaxation time distribution, with lower values indicating increased breadth (and therefore dynamic heterogeneity) \cite{Ediger2000}.
            Given this context, the increase in $\beta_\text{sw}$ implies that the systems are becoming more homogeneous as far as bond exchange is concerned as the temperature increases.
            The inclusion of \gls{ops} nanofillers does not alter $\beta_\text{sw}$ significantly while the addition of \gls{oaps} lowers it.
            It is reasonable to assume that \dgafdoaps has a more heterogeneous relaxation, as the presence of grafted nanofillers should result in local inhibition of bond exchange in the network, leading to greater spatial variations in \gls{ber} kinetics.
            The values of average \gls{ber} lifetime $\tau_\text{sw, ave}$ (\cref{fig:arrh}) follow the same tendency as the \gls{ber} lifetime.

            Although the number of \gls{ber} events and \gls{csw} yield similar information, the latter is significantly more sensitive to differences between the systems.
            Using \gls{csw} is fairly common in the \gls{cg} vitrimer literature \cite{Wu2019,Zhao2023} and similar behaviors are reported in those studies.
            We also recognize that the reported \gls{ber} lifetimes are much lower than experimental stress relaxation lifetimes \cite{RuizDeLuzuriaga2016,Azcune2021,Hao2023}; this is logical given that the approach taken here uses atomistic level data from strain-free systems, while the experimental literature considers macroscopic stress relaxation data.
            Thus, the systems simulated here show different length and timescales, but also lack the presence of applied strain.

        \subsubsection*{Mean Square Displacements}

            \Glsxtrfullpl{msd} are used to describe the mobility of atoms.
            The type of motion as well as the magnitude of the atoms' mobility can be extracted from \gls{msd} curves \cite{Phillies2025}.
            They can be determined experimentally by neutron scattering as well, with extrapolation to $t_\infty$ yielding the diffusion coefficient.

            From the position of all atoms throughout the simulations, the \gls{msd} was calculated using
            \begin{equation}
                g_\text{1} (t) =
                \biggl\langle
                \overline{
                    |\mathbf{r}_i (t) - \mathbf{r}_i (t_\text{0}) - (\mathbf{r}_\text{cm} (t) - \mathbf{r}_\text{cm} (t_\text{0}))|^2
                }
                \biggr\rangle
            \end{equation}
            where $\mathbf{r}_i (t)$ is the position vector of atom $i$ at time $t$.
            The term $(\mathbf{r}_\text{cm} (t) - \mathbf{r}_\text{cm} (t_\text{0}))$, where $\mathbf{r}_{cm}$ is the position of the center of mass of the system, was added to correct movement of the atoms associated with movement of the whole system.
            The bar and angle brackets represent an average over dimensions and atoms, respectively.
            The simulations were carried out for \qty{20}{\nano\second} at \qty{1}{\atmosphere} and at \qtyrange{325}{450}{\kelvin} in steps in \qty{25}{\kelvin}, \qty{500}{\kelvin}, and \qty{600}{\kelvin}.
            During those simulations, the disulfide \glspl{ber} were enabled using the REACTER protocol.

\begin{figure}
                \centering
                \captionsetup{width=3.33in}
                \includegraphics{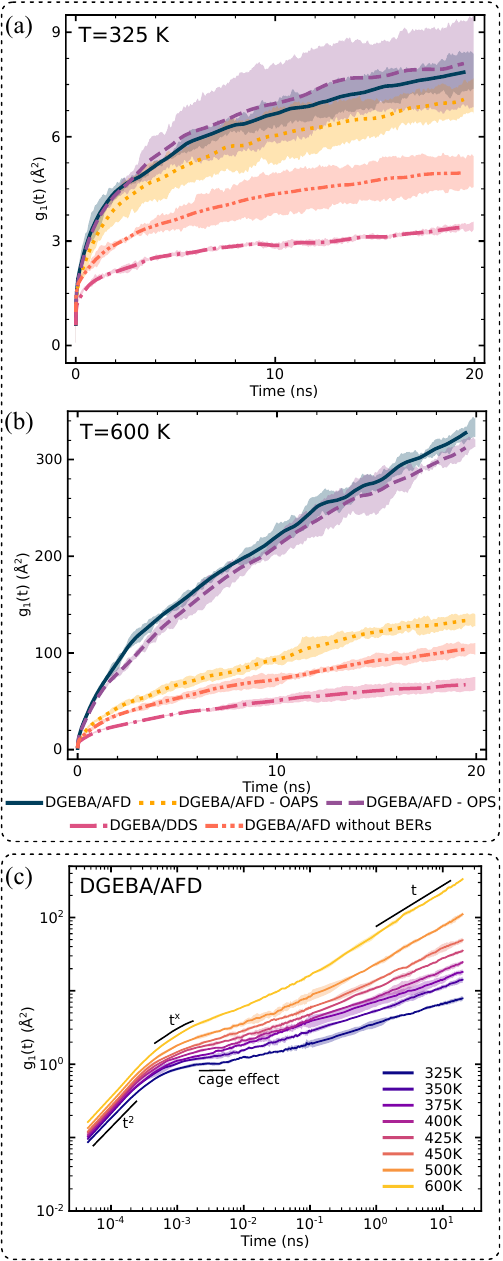}
                \caption{
                    \Glsxtrlong{msd} $g_\text{1} (t)$ of all atoms at
                    (a) \qty{325}{\kelvin} and
                    (b) \qty{600}{\kelvin}.
                    (c) An example of \gls{msd} data for \dgafd (log-log scale).
                    Shaded regions are standard deviations over the three replicates.
                }
                \label{fig:msd-summary}
            \end{figure}

            The \gls{msd} curves for all systems at low (\qty{325}{\kelvin}) and high temperature(\qty{600}{\kelvin}) are shown in \cref{fig:msd-summary}a and b, respectively.
            The \gls{msd} curves for all temperatures are shown in \cref{fig:msd}.
            At low temperatures, the inclusion of nanoparticles in the vitrimer does not impact the \gls{msd} significantly.
            However, at high temperatures, the inclusion of \gls{oaps} nanofillers decreases the \gls{msd} while no significant impact is noted for the \gls{ops} nanofillers.
            At all temperatures disabling the \glspl{ber} in the \dgafd system results in a significant decrease in mobility of the network's atoms.
            This is an indicator that, even at low temperatures, the vitrimer network may be able to reorganize itself significantly, suggesting lower creep resistance, which has already been studied atomistically for \dgafd \cite{Singh2024}.
            \dgdds shows the lowest \gls{msd}, revealing that while the absence of \glspl{ber} is indeed a major factor in the loss of mobility of the network, the rigidity of its constituents also has a significant impact.
            Finally, the grafted \gls{poss} cages in the \dgafdoaps system are less mobile than the ungrafted \gls{poss} cages in the \dgafdops system, showing a decrease in \gls{msd} even compared to the rest of the network (see \cref{fig:msd-poss}).

            The \gls{msd} data shown in \cref{fig:msd-summary}c also provides information about the diffusion regimes: at short times, $g_\text{1} (t)\sim t^2$, indicative of the collision-free ballistic regime.
            At intermediate times, $g_\text{1} (t)\sim t^x$, indicative of the subdiffusive regime.
            Finally, at long times, $g_\text{1} (t)\sim t$, indicative of the free diffusion regime \cite{Bennemann1998}.
            At low temperatures, a plateau just beyond the ballistic regime is observed, showcasing the cage effect imposed by neighboring atoms \cite{Zhao2023}.

            We note similar behavior between \dgafd and \dgafdops as far as the \gls{msd} results are concerned.
            In contrast, \dgafdoaps shows a significant decrease in mobility and a more pronounced cage effect at low temperatures.
            This trend is in line with the \gls{ffv} results, in that, all other things being equal, mobility is expected to be higher when more free volume is present.
            Self-diffusion coefficients at different temperatures follow the same trend for all systems, and collapse into a single curve when compared to the \gls{ber} lifetime (see \cref{fig:diffusion}).
            Both of these results suggest that our vitrimeric systems behave more like thermosets with accelerated motion than viscoelastic liquids.
            However, to study the motion of segments in the material, we cannot solely consider the motion of all atoms.

        \subsubsection*{Segmental Dynamics}

            In atomistic polymer simulations, segmental dynamics are typically measured using the decorrelation of the backbone's orientation, with faster decorrelation linked to faster segmental relaxation \cite{Karayiannis2004,Tsolou2006,Rissanou2014}.
            Although many implementations of this concept exist in the literature, we have chosen decided to use the \glsxtrlong{p1} \gls{p1} \cite{Vogiatzis2014,Kallivokas2019,Ricci2020} due to its robust definition for atomistic networks:
            \begin{equation}
                \gls{p1} = \langle \mathbf{v} (t) \cdot \mathbf{v} (t_\text{0}) \rangle
            \end{equation}
            where $\mathbf{v} (t)$ is the unit vector of a segment.
            The angle brackets represent an average over segments.
            The orientation of the backbone was defined using segments representing half-monomers.
            \gls{afd} segments were defined from amine to sulfur and \gls{dgeba} segments from the ether oxygen to the central carbon (see \cref{fig:segments}).
            \gls{poss} nanofillers and their functional groups were not taken into account for the definition of segments.
            The segmental lifetimes were obtained in the same fashion as the \gls{ber} lifetimes.
            \Gls{p1} values were calculated during simulations carried out for {\qty{20}{\nano\second}} at \qty{1}{\atmosphere} and at \qtyrange{325}{450}{\kelvin} in steps in \qty{25}{\kelvin}, \qty{500}{\kelvin}, and \qty{600}{\kelvin}.
            During those simulations, the disulfide \glspl{ber} were enabled using the REACTER protocol.

            The \gls{p1} curves as a function of time for all temperatures of \dgafd are given in \cref{fig:dynamics}c, while those for the nanocomposite systems are shown in \cref{fig:p1}.
            Complete relaxation to $\gls{p1}=0$ is not observed during our simulations.
            The \gls{kww} fitting parameters $\tau_\text{seg}$ and $\beta_\text{seg}$ are reported in \cref{fig:p1}d and the $\tau_\text{ave,seg}$ values are shown in \cref{fig:arrh}.
            As in the case of the \gls{ber} lifetimes, the segmental lifetimes of \dgafd are smallest, and the inclusion of nanofiller increases them.
            \dgafdoaps shows the largest increase, while \dgafdops gives intermediate values.
            Also in line with the \gls{csw} results, the \gls{p1} data more effectively differentiates \dgafd and \dgafdops than the \gls{msd} data.

            The aforementioned parallels notwithstanding, it is important to note that the segmental lifetimes are much larger in magnitude than the \gls{ber} lifetimes.
            This implies that, in the context of the simulations carried out here at least, the segmental relaxation is slower than the \gls{ber} relaxation.
            This contradicts experimental work indicating that segmental dynamics are the limiting factor in vitrimer stress relaxation \cite{Branham-Ferrari2026,Cheng2025,Cheng2026}.
            In the vitrimers described in this work, however, \gls{tg} exceeds \gls{tv}, which is not the case for all vitrimers.
            Of note in this context, the experimental work of \textcite{Castro2021} with \dgafd provides evidence in line with our simulation results, with \gls{ber}-induced relaxation observed to be faster than segmental relaxation.
            Although \gls{p1} finds frequent use in the atomistic polymer simulation literature, to the best of our knowledge, segmental dynamics have not been probed as of this writing in the case of atomistic simulations of vitrimers.

        \subsubsection*{Arrhenian-like Fits}

            The stress relaxation behavior of vitrimers has been extensively studied using Arrhenian-like fits of the characteristic relaxation time
            \cite{Brutman2014,Martins2023,G.Ricarte2024}.
            It is an important mean of characterizing vitrimers as it yields information about the energy needed to reorganize the network and allows quantitative comparison between vitrimeric materials.
            Recently, it was proposed that the stress relaxation behavior of vitrimers may be described by a composition of two distinct relaxation phenomena associated with segmental motion and \glspl{ber} \cite{Castro2021,Ghosh2021,Martins2023,Branham-Ferrari2026,Ge2025,Cheng2025,Cheng2026,Tsai2026}.
            Here, we study the Arrhenian-like fits of lifetimes associated with both phenomena to compare the dynamics associated.

            The dependence of the average relaxation lifetimes on temperature follows an Arrhenian-like relationship \cite{Brutman2014}
            \begin{equation}
                \tau_\text{ave, m} (T) = \tau_\text{0, m} \exp\left( \frac{E_\text{a, m}}{RT} \right)
            \end{equation}
            where $\tau_\text{0, m}$ is an exponential prefactor, $E_\text{a, m}$ is the activation energy of the relaxation phenomenon and $m$ is the type of relaxation, \gls{ber} or segmental.
            In this study, both the average lifetimes associated with \gls{ber} and segmental motion were fitted separately.
            As both \gls{csw} and \gls{p1} showed slow dynamics at low temperatures, almost no relaxation occurred during the simulations, resulting in significant uncertainties in the parameters derived from the associated \gls{kww} fits.
            Error-weights were used for the Arrhenian-like fits in order to account for the increased uncertainties associated with lifetimes calculated at lower temperatures.

\begin{figure}
                \centering
                \captionsetup{width=3.33in}
                \includegraphics{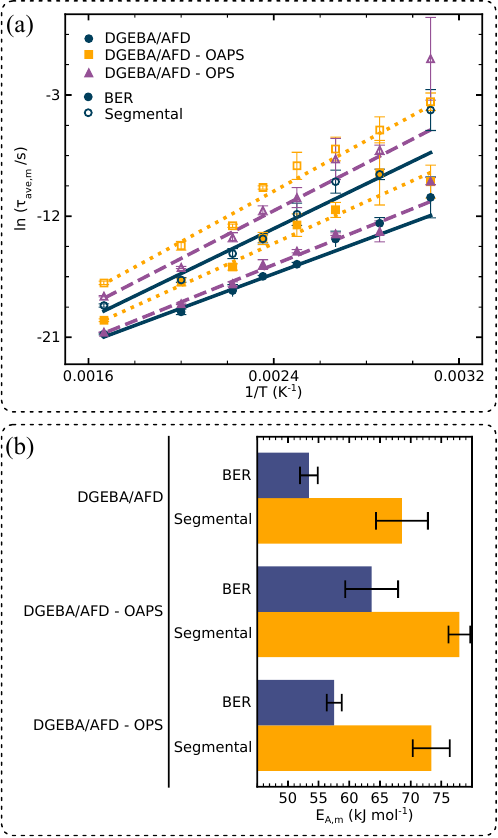}
                \caption{Results of Arrhenian-like fits. Shown are
                    (a) Arrhenian plots for relaxation times associated with both \gls{ber} and segmental dynamics.
                    (b) Activation energies for both \gls{ber} and segmental dynamics.
                    Error bars are standard deviations over the three replicates.
                }
                \label{fig:arrh}
            \end{figure}

            The Arrhenian-like fits and associated activation energies are shown in \namecrefs{fig:arrh} \ref{fig:arrh}a and \ref{fig:arrh}b, respectively, for both \gls{ber} and segmental dynamics.
            The inclusion of \gls{oaps} nanofillers slows the dynamics more than \gls{ops} while \gls{ber} dynamics remain faster than segmental dynamics in all cases.

            The activation energies calculated with the Arrhenian-like fits show shifts parallel to those observed for relaxation lifetimes in the presence of \gls{poss} nanofillers, with \gls{oaps} causing a large increase and \gls{ops} causing a more modest increase.
            Moreover, a near-constant offset is observed between the activation energies associated with \gls{ber} and segmental dynamics, with $E_\text{a,seg} - E_\text{a,sw}$ taking a value from \qtyrange{14.3}{15.8}{\kilo\joule\per\mole} in all cases.
            While the origins of this behavior require further study, this finding suggests that the inclusion of nanofillers has a similar impact on dynamics associated with both segmental motion and \glspl{ber}.
            We also report in \cref{tab:arrh_fit} the $\tau_0$ prefactor values.
            However, as the standard deviations over the three replicates are similar to or larger than the values themselves, we have refrained from further interpretations.

            While multiple experimental studies have shown that the addition of nanofillers in vitrimer systems tends to slow the stress relaxation \cite{Schenk2022,Hajiali2021,Legrand2016}, to the best of our knowledge, no other simulation studies have investigated a similar result to date.
            Among experimental studies of vitrimer nanocomposite examining the impact of nanofiller functionalization on stress relaxation, \textcite{Legrand2016} also reported slower stress relaxation for nanocomposites than for the pure vitrimer.
            However, they also showed that addition of a grafted nanofiller, with a functionalization able to participate in the \glspl{ber}, accelerates stress relaxation compared to the ungrafted nanofiller.
            While this seemingly contradicts our results, our grafted \gls{oaps} nanofiller does not share this ability of participating in the \glspl{ber}, which is most likely the key factor here.

            The $\Delta E_\text{sw}$ we calculated for \dgafd is also close to the $\Delta G^\text{TS}$ calculated by \textcite{Irigoyen2019} for the disulfide exchange of a similar molecule (4-(1-hydroxyethylamino){\allowbreak}phenyl disulfide, referred to the authors as $\text{PD}-\text{R}_4$) using density function theory calculations.
            The discrepancy of \qty{10}{\kilo\joule\per\mole} between our result and that of \textcite{Irigoyen2019} can be explained by the presence of a vitrimer matrix around the bond exchange event, limiting movement, and a simplified reaction mechanism on our end.

            Lastly, we note that, in contrast to the approach taken here using molecular level data from strain-free systems, Arrhenian-like fits typically do not work except at temperatures well above \gls{tg} when applied to macroscopic stress relaxation data \cite{Brutman2014,Azcune2021}.
            When nearing \gls{tg}, the Vogel-Fulcher-Tammann model is often used to account for super-Arrhenian behaviors \cite{Cheng2026}.
            Consistent with the distinction noted above in the nature of the data in question, however, we do not note a significant break in linearity in \cref{fig:arrh}a that would warrant the use of this model or removing the low temperatures from the Arrhenian-like fits.

\section*{Conclusions}

    Atomistic \gls{md} simulations of grafted and ungrafted
    vitrimer nanocomposites revealed the impact of \gls{poss} nanofillers on the structure, thermomechanical properties and dynamics of \dgafd as a model epoxy vitrimer system.
    The simulations used the REACTER protocol \cite{REACTER} to realize both the curing of the network and the \glsxtrlongpl{ber}.

    Overall, the nanofillers' impact on \dgafd's structural and thermomechanical properties can be understood as dependent on either the \gls{ffv} or the local variations in crosslink density.
    The addition of the \gls{oaps} grafted nanofiller increased the crosslink density, the \gls{tg} and the Young's modulus, while decreasing the free volume and \gls{cte}.
    In contrast, the addition of the \gls{ops} ungrafted nanofiller decreased the crosslink density and had no significant impact on the \gls{tg}, free volume or Young's modulus, but increased the \gls{cte}.
    Methods were developed to predict realistic crosslink densities matching those calculated based on ideal network structures and to confirm the dispersion of nanofillers in the systems via a novel skewness-voxel method.

    We compared our results for the unfilled \dgafd vitrimer and for \dgdds as a thermoset control with the experimental and the simulation literature.
    Results for density, \gls{tg}, \gls{ffv}, \gls{cte} and Young's modulus match well with those reported in the literature for \dgafd, while the \gls{tg} and \gls{cte} of \dgdds are slightly underestimated but still within the range of reported values.

    Similar trends are observed when considering the cumulative number of \glspl{ber} and the \glspl{msd}, with \gls{oaps} addition reducing both and \gls{ops} addition resulting in negligible changes.
    The \glsxtrlong{csw} \gls{csw} and the \glsxtrlong{p1} \gls{p1} are, however, more sensitive probes of dynamics.
    Both metrics reveal that the inclusion of either nanofiller slowed both \gls{ber} and segmental dynamics, though as above, \gls{ops} showed significantly less impact on the measured lifetimes compared to \gls{oaps}.
    For the vitrimer systems studied in this work, segmental lifetimes were systematically longer than \gls{ber} lifetimes.

    Complementing these results, simulations of \dgafd with disulfide bond exchange disabled effectively highlight the impact of \glspl{ber} on the properties of the material: turning off bond exchange increases \gls{tg} significantly, while decreasing \gls{ffv}, \gls{cte} and \gls{msd}, revealing that \gls{ber}-enabled relaxation pathways and network reorganization play an important role in the determination of these properties, even at temperatures well below \gls{tv}.
    Comparing these simulations with the \dgdds system also shows that hardener rigidity has a critical impact on the \gls{rdf} and decreases significantly mobility, although less so than \glspl{ber}.

    Overall our framework for simulating vitrimer nanocomposites quantitatively predicts the structure and thermomechanical properties of these materials.
    In particular, extracting information on the \gls{ber} kinetics and segmental dynamics has contributed to our understanding of the impact of grafted and ungrafted nanofillers on a vitrimer's network reorganization and bond exchange process.

    Such knowledge provides a critical basis for the development of a better understanding of stress relaxation behavior in vitrimers, various theories linking \glspl{ber}, segmental dynamics and experimental stress relaxation data \cite{Castro2021,Ghosh2021,Martins2023,Branham-Ferrari2026,Ge2025,Cheng2025,Cheng2026,Tsai2026}.

    Finally, what these efforts make clear is that current simulation methodologies require explicit treatment of \glspl{ber} and to scaling of their kinetics using an empirical probability function.
    Steps to improve this situation have already been taken recently for vitrimers \cite{Kamble2022,Zheng2025b,Uyama2026,Li2026a}, but a generalized approach is still lacking.
    Machine learning interatomic potentials (MLIPs) \cite{Jacobs2025} could be a generic solution for the simulations of vitrimers that is inherently capable of considering \glspl{ber}, without the need for an empirical scaling rate.
    In parallel with attempts to reveal the relationship between \glspl{ber} segmental dynamics and stress relaxation, future work along these lines represents a promising frontier in the computational studies of these interesting and important materials.

\section*{Acknowledgments}
    This work was supported by the Fonds National de la Recherche Luxembourg through grant PRIDE21\allowbreak/16748260\allowbreak/SusPoCo as part of a larger effort to develop sustainable polymer composites.
    Simulations were performed on LuxProvide's MeluXina, the University of Luxembourg's Iris and the University of Surrey's Eureka2 supercomputers.
    The authors thank Dr.~Josh Berryman and Dr.~Killian Bourdon for helpful discussions.

\section*{Data Availability}
    In an effort to promote Open Science practices, the LUNAR code used to generate initial systems, the LAMMPS and Python code used to perform our simulations, and the Python code used to process the data are available on the following GitHub page: \href{https://github.com/nova-explorer/vast-pea}{https://github.com/nova-explorer/vast-pea}.

    Results presented in bar charts are also given as tables in \cref{si:data}.
    Other results can be made available upon request.

\printbibliography 

\clearpage
    \appendix
    \renewcommand{\thetable}{S\arabic{table}}
    \renewcommand{\thefigure}{S\arabic{figure}}
    \renewcommand{\thesection}{S\arabic{section}}
    \renewcommand{\theequation}{S\arabic{equation}}
    \renewcommand*\contentsname{Supplementary Information}
    \tableofcontents

\section{Methodology}
    \label{si:methodology}

    \subsection{Simulation Protocols}
        \label{si:protocols}

        \begin{figure}[H]
            \centering
            \includegraphics{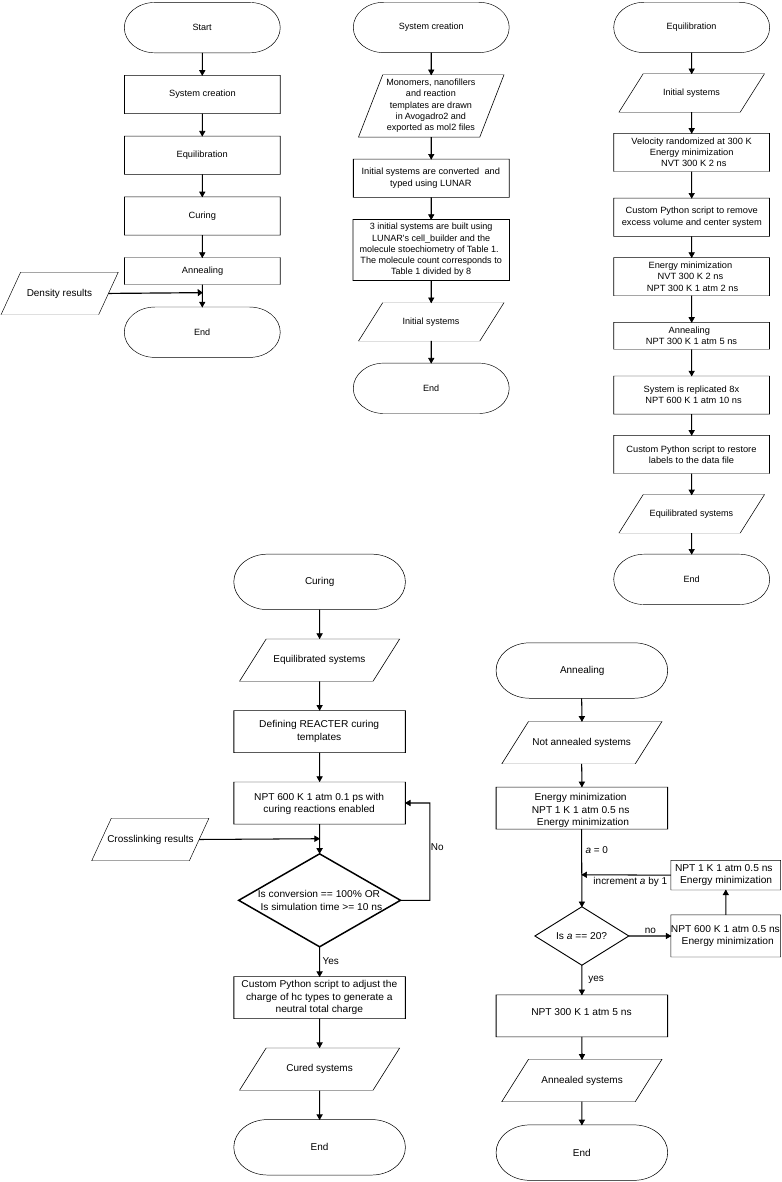}
            \caption{Schematics of the simulation protocols for system preparation.
            }
            \label{fig:method-1}
        \end{figure}

        \begin{figure}[H]
            \centering
            \includegraphics{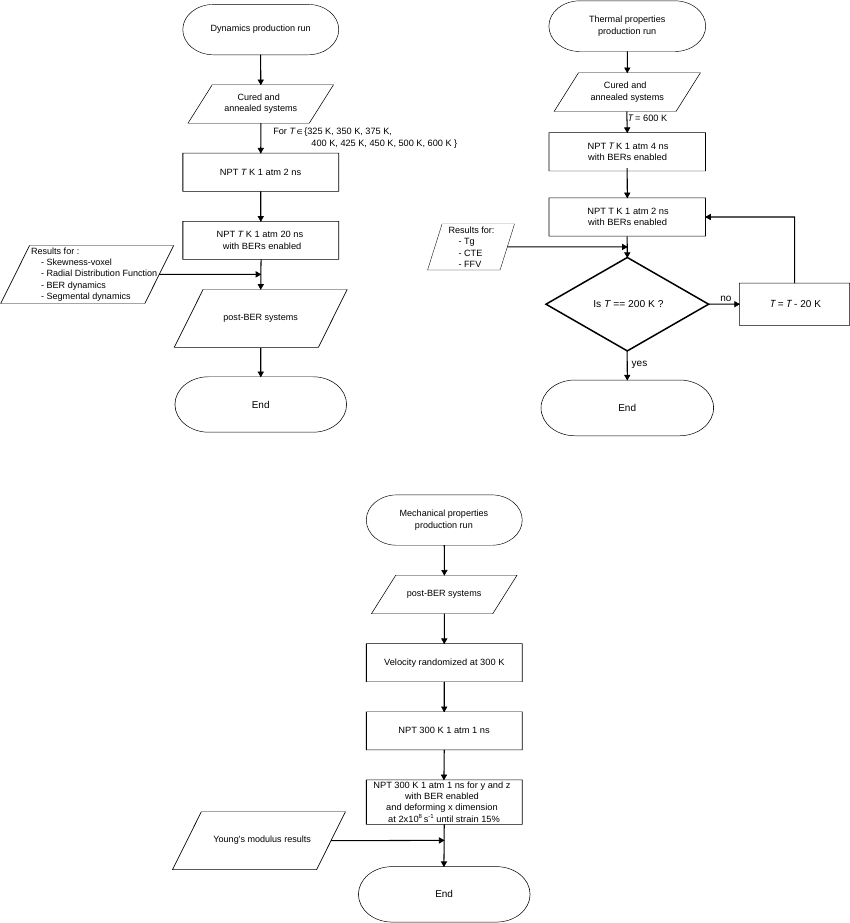}
            \caption{Schematics of the simulation protocols for production runs.
            }
            \label{fig:method-2}
        \end{figure}

    \subsection{Pre-Reacted Templates}
        \label{si:templates}

        \begin{figure} [H]
            \centering
            \includegraphics{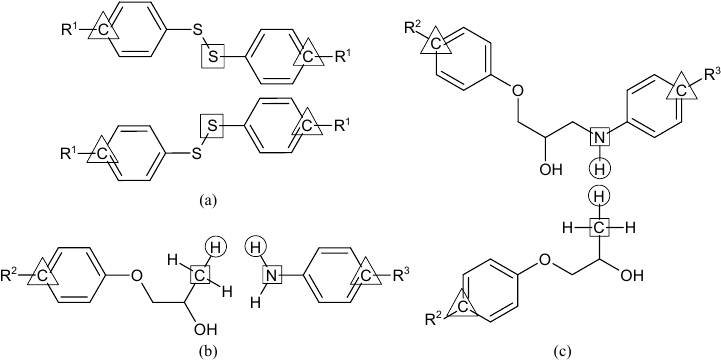}
            \caption{Pre-reaction templates implemented.
                Square are initiator atoms, triangle are edge atoms and circles are deleted atoms.
                $R^1$ corresponds to an amine connected to either one or two \gls{dgeba} molecule.
                $R^2$ corresponds to the rest of a \gls{dgeba} molecule.
                $R^3$ corresponds to either the rest of a \gls{afd} or a \gls{oaps} molecule.
                (a) For the disulfide \gls{ber}. Note that this reaction is reversible.
                (b) For the first step of the curing reaction.
                (c) For the second step of the curing reaction.
            }
            \label{fig:reaction-templates}
        \end{figure}

    \subsection{Simulation Details}
        \label{si:sim-details}

        LUNAR default type attributions were modified so that the sulfur atom in \gls{dds} is recognized as sf type and the silicon atoms in both \gls{oaps} and \gls{ops} are recognized as osi type.

        The class2 style potentials were used for bond, angle, dihedral and improper interactions.
        The non-bonded interactions were represented by the class II 6/9 Lennard-Jones potential and a Coulombic term.
        Lennard-Jones pairs were mixed using the sixthpower form, and a long-range Van der Waals correction was added.
        Weights on non-bonded forces between 1-2 and 1-3 pairs were set to 0.
        Weights on non-bonded forces between 1-4 pairs were, however, set to 1.
        Energy minimization steps were realized using a conjugate-gradient method, with a stopping tolerance for energy and force of, respectively, \num{1e-4} and \qty{1e-6}{\kilo\calorie\per\mole\per\angstrom}.

        A distance scale of 1 was used during packing, resulting in an initial density of about \qty{0.03}{\gram\per\cubic\centi\meter}.

        Once REACTER changed the topology molecules, the atoms specified in the templates were moved to a NVE ensemble for \qty{500}{\femto\second} in order to stabilize the reaction site.
        Within this NVE ensemble, atoms' movement was restricted to \qty{0.03}{\angstrom} per timestep.

        During the \glspl{ber}, an additional constraint that the non-initiator unbonded disulfide pair must also be with the reaction cutoff was applied so that the bond exchange process remain physical.

    \subsection{Probability of Reaction}
        \label{si:prob-reaction}

        The probability of reaction for the disulfide bond exchange developed by \textcite{Singh2020} was slightly modified in this work.
        Those modifications are highlighted and justified here.

\begin{figure} [H]
            \centering
            \includegraphics{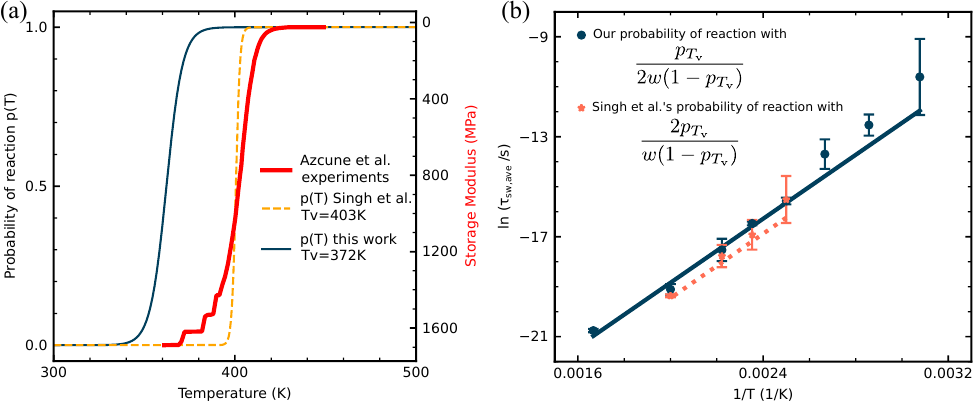}
            \caption{
                (a) Probability of reaction of disulfide \gls{ber}.
                (b) Arrhenian plot for the \glsxtrlong{csw} average lifetimes using the equation for probability of reaction in the literature and our correction.
                Error bars are standard deviations over the three replicates.
                }
            \label{fig:ber_proba}
        \end{figure}

        First, the equation was modified.
        The original equation \cite{Singh2020} is
        \begin{equation}
            p(T) = \frac{1}
            {
                \left[ \exp\left(
                    - \frac{2\ptv} {w\left(1-\ptv\right)} (T-\gls{tv})
                    - \ln\left( \frac{\ptv} {1-\ptv} \right)
                \right) + 1 \right]
            }
        \end{equation}
        where all variables have the same definition as in \cref{eq:ber_proba}.
        The only modification applied to the equation in this work is the $2$ in $\frac{2\ptv} {w\left(1-\ptv\right)}$ that was moved to the denominator.
        This allows the width of the sigmoidal curve to correctly be of $w$.
        The initial equation from \textcite{Singh2020} was considered to be too steep and did not respect the transition width they described (shown in \cref{fig:ber_proba}).

        Second, the $w$ and \ptv parameters were kept as the recommended values from \textcite{Singh2020} and confirmed to be the best fitting parameters to match the experimental storage modulus of \dgafd \cite{Azcune2021}.
        However, \textcite{Singh2020} originally assumed that $\gls{tv} = \gls{tg} = \qty{403}{\K}$, which is not the case for \dgafd \cite{RuizDeLuzuriaga2016-correction,Azcune2021,RuizDeLuzuriaga2022,Hao2023}.
        The assumption that a sigmoidal-shaped probability could be used is kept (also confirmed by \textcite{Zheng2025b} as explained in main text), however it was considered best to assume that this transition happens at the experimental \gls{tv}.

        A comparison of both probabilities of reaction, along with an experimental storage modulus from the literature \cite{Azcune2021} of \dgafd is shown in \cref{fig:ber_proba}a.
        Here, the increase in \gls{dma} storage modulus is centered around \gls{tg}.
        The probability of reaction from \textcite{Singh2020} is thus clearly centered around that value, while not correctly respecting the width of transition of \qty{20}{\kelvin}.
        Our corrected probability of reaction is centered around the reported experimental \gls{tv} but also respects that transition window.
        The impact this change has on the dynamics of \glspl{ber} is also offered in \cref{fig:ber_proba}b.
        The overall \gls{ber} lifetimes and the resulting activation energy are not significantly altered.

\section{Results}
    \label{si:results}

    \subsection{Crosslink Density}
        \label{si:crosslink_density}

\begin{figure}[H]
            \centering
            \includegraphics{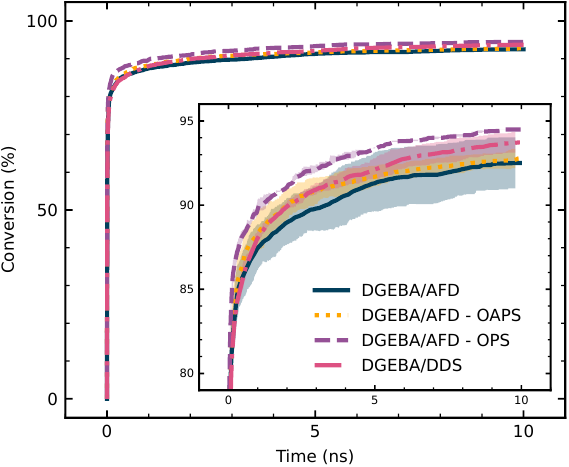}
            \caption{Level of conversion as a function of time.
                (inset) Zoomed level of conversion as a function of time.
                Shaded regions are standard deviations over the three replicates.
            }
            \label{fig:curing_si}
        \end{figure}

        The level of conversion was obtained using
        \begin{equation}
            X = \frac{n}{n_\text{tot}}
        \end{equation}
        where $n$ is the number of crosslinks, $n_\text{tot}$ is the total number of crosslinks possible.
        Crosslinks, in this case were defined as a bond created between the epoxy of a \gls{dgeba} and one of the amine of a \gls{afd}, \gls{dds} or \gls{oaps} molecule.
        Overall, the fractions of crosslinks increases rapidly in the first nanosecond of simulation, then gradually converges, as shown in \cref{fig:curing_si}.

        An exponential convergence fit was realized to predict the time needed to reach full conversion.
        The equation used is \cite{Harris2001}
        \begin{equation}
            X = X_\infty - \frac{\alpha}{t^\gamma}
        \end{equation}
        where $X$ is the level of conversion, $X_\infty$ is the converged level of conversion at infinite time, $\alpha$ and $\gamma$ are empirical fitting parameters.
        The fitting parameters for each system along with the simulation time extrapolated to reach \qty{98}{\percent} conversion are noted in \cref{tab:curing_convergence}.

        \begin{table}[H]
            \begin{center}
            \begin{tabular}{c c c c c c}
                \hline
                System     &     $X_\infty$    &     $\alpha$     &      $\gamma$     & $R^2$ & $t_{X=\qty{98}{\percent}}$ ($\mu$s) \\
                \hline
                \dgafd     & 98.754$\pm$0.009  & 11.11$\pm$0.01   & 0.2502$\pm$0.0002 &  0.97 &  46.8 \\
                \dgafdoaps & 98.388$\pm$0.005  & 14.19$\pm$0.01   & 0.2201$\pm$0.0001 &  0.99 & 563.6 \\
                \dgafdops  & 100.680$\pm$0.008 & 9.815$\pm$ 0.006 & 0.2439$\pm$0.0001 &  0.99 &   0.4 \\
                \dgdds     & 102.288$\pm$0.009 & 10.609$\pm$0.009 & 0.2336$\pm$0.0002 &  0.97 &   0.2 \\
                \hline
            \end{tabular}
            \end{center}
            \caption{Fitting parameters for the exponential convergence fits of the level of conversion. $t_{X=\qty{98}{\percent}}$ is the hypothetical simulation time needed to reach \qty{98}{\percent} conversion for each system.
                }
            \label{tab:curing_convergence}
        \end{table}

\begin{figure}[H]
            \centering
            \includegraphics{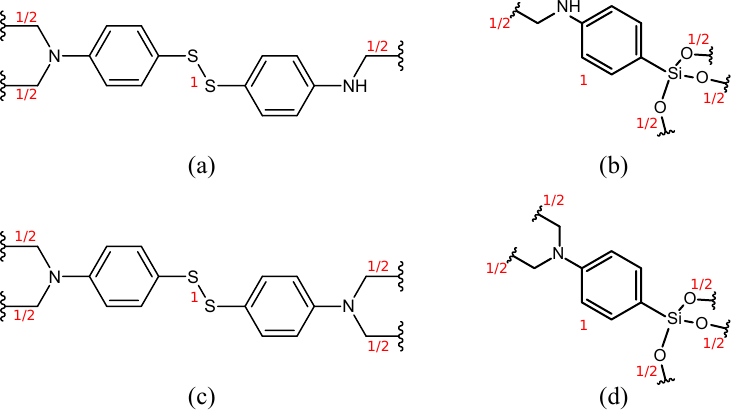}
            \caption{Schematic representation of the count of elastically effective chains per crosslink.
            Different cases are reported for
            (a, c) \gls{afd} crosslinks.
            (b, d) \gls{oaps} crosslinks.
            If the number of crosslinking chains was lower than shown, \num{0} elastic effective chains were counted.
            }
            \label{fig:crosslinks_si}
        \end{figure}

        In order to calculate the number of elastically effective chains, three types of crosslinks are considered, being the amines on \gls{afd}, \gls{dds} and \gls{oaps}.
        For \gls{afd} crosslinks, the calculation is shown in \namecrefs{fig:crosslinks_si} \ref{fig:crosslinks_si}a and \ref{fig:crosslinks_si}c.
        If the number of crosslinking chains on an \gls{afd} is \num{2} or less, \num{0} elastically effective chains are counted.
        The calculation for \gls{dds} crosslinks is realized in the same way.
        For \gls{oaps} crosslinks, the calculation per functionalization is shown in \namecrefs{fig:crosslinks_si} \ref{fig:crosslinks_si}b and \ref{fig:crosslinks_si}d.
        If the number of crosslinking chain for a functionalization is \num{0}, \num{0} elastic effective chains are counted.

        To calculate the idealized network crosslink densities, we used \cite{Rubinstein2003}
        \begin{equation}
            \nu = \frac{\rho}{M_\text{s}} = \frac{\rho}{M_\text{c}/n_\text{c}}
        \end{equation}
        where $\nu$ is the crosslink density, $\rho$ is the macroscopic density, $M_\text{s}$ is the number average molar mass of a network strand, $M_\text{c}$ is the molar mass of a crosslink and $n_\text{c}$ is the number of elastically effective chains per crosslink.

        \begin{equation*}
        \begin{aligned}
            \nu_\text{\dgafd} &= \frac{n_\text{c}\rho}{M_\text{AFD} + 4 M_\text{DGEBA}/2} \\
            &= \frac{(3)(\qty{1.22}{\gram\per\cm\cubed})}{(\qty{248.37}{\gram\per\mole}) + 2 (\qty{340.42}{\gram\per\mol})} \\
            &= \qty{3938.83}{\mol\per\meter\cubed}
        \end{aligned}
        \end{equation*}

        The density for \dgafd was taken as the one reported from \cite{Azcune2021}.
        \dgdds was calculated with the same equation but with a density of \qty{1.24}{\gram\per\cm\cubed} \cite{Min1993,Zhao2024a}.
        For the nanocomposite systems, we have to take into account the \gls{poss} nanofillers as part of the crosslinks.
        For \gls{oaps}, the new crosslink was defined as a full \gls{oaps} linked to \num{16} \gls{dgeba}.
        First, we calculate the mass fraction of this crosslink $a$:
        \begin{equation*}
        \begin{aligned}
            a &= \frac{0.05}{ \frac{M_\text{OAPS}}{M_\text{OAPS} + 16 M_\text{DGEBA}} }
            &= \frac{0.05}{ \frac{(\qty{1153.63}{\gram\per\mol})} {(\qty{1153.63}{\gram\per\mol}) + 16(\qty{340.42}{\gram\per\mol})} }
            &= 0.168
        \end{aligned}
        \end{equation*}
        where \num{0.05} is the mass fraction of \gls{oaps} in the system.

        \begin{equation*}
        \begin{aligned}
                & \nu_\text{\dgafdoaps} = \frac{\rho}{(1-a) M_\text{s,AFD} + a M_\text{s,OAPS}} \\
            &= \frac{\rho} { (1-a)\frac{M_\text{AFD} + 4 M_\text{DGEBA}/2}{n_\text{c,AFD}} + a\frac{M_\text{OAPS} + 16 M_\text{DGEBA}/2}{n_\text{c,OAPS}} } \\
            &= \frac{(\qty{1.23}{\gram\per\cm\cubed})}{ (1-(0.168))\frac{(\qty{248.37}{\gram\per\mole}) + 4(\qty{340.42}{\gram\per\mol})/2}{(3)} + (0.168)\frac{(\qty{1153.63}{\gram\per\mol}) + 16(\qty{340.42}{\gram\per\mol})/2}{(28)} } \\
            &= \qty{4386.79}{\mole\per\meter\cubed}
        \end{aligned}
        \end{equation*}

        The ideal network crosslink density for \dgafdops was defined similarly.
        The new crosslink was defined as a full \gls{ops} and an \gls{afd} linked to \num{4} \gls{dgeba}, thus taking into account the dilution effect that ungrafted nanofiller has on the crosslink density.

        The crosslink density of networks are typically estimated by their storage modulus in the rubbery regime \cite{Rubinstein2003}.
        Two main theories exist, being the \glsxtrlong{ant} (\gls{ant}) and the \glsxtrlong{pnt} (\gls{pnt}).
        In the \gls{ant}, the crosslinking points are considered as pinned on an elastic background, but otherwise not moving.
        According to the \gls{ant}, the storage modulus of a network is
        \begin{equation}
            E = 3 \nu R T
        \end{equation}
        where $E$ is the storage modulus, $R$ is the gas constant and $T$ is the temperature.
        The \gls{ant}, however deviates at crosslink densities higher than \qty{1500}{\mole\per\meter\cubed} \cite{Charlesworth1988}, where it becomes necessary to use the \gls{pnt}.
        In the \gls{pnt}, the crosslinking points can fluctuate in the network.
        According to the \gls{pnt}, the storage modulus of a network is
        \begin{equation}
            E = (1-\frac{2}{f}) 3 \nu R T
        \end{equation}
        where $f$ is the functionality of the crosslinking points.

        Both models are used in the experimental literature to estimate the crosslink density of a network \cite{Azcune2021}.
        They can give an estimation of the crosslink density for relative comparisons, but cannot predict accurately the idealized network crosslink density.
        Below are shown example calculations for \dgafd using data from the experimental literature \cite{Azcune2021}.
        In the case of the \gls{pnt}, the crosslinking points are considered to be the same as above, the amines of \gls{afd} molecules.

        \begin{equation*}
        \begin{aligned}
            \nu_\text{ANT, \dgafd} &= \frac{E}{3RT} \\
            &= \frac{(\qty{25e6}{\pascal})}{3(\qty{8.314}{\joule\per\kelvin\mole})(\qty{445}{\kelvin})} \\
            &= \qty{2251.5}{\mol\per\meter\cubed}
        \end{aligned}
        \end{equation*}

        \begin{equation*}
        \begin{aligned}
            \nu_\text{PNT, \dgafd} &= \frac{E}{3RT (1-\frac{2}{f})} \\
            &= \frac{(\qty{25e6}{\pascal})}{3(\qty{8.314}{\joule\per\kelvin\mole})(\qty{445}{\kelvin}) (1-\frac{2}{(3)})} \\
            &= \qty{6754.6}{\mol\per\meter\cubed}
        \end{aligned}
        \end{equation*}

        Calculations for \dgdds were realized in the same way using $E=\qty{25e6}{\pascal}$ and $T=\qty{526}{\kelvin}$ \cite{Liu2017}, resulting in $\nu_\text{ANT, \dgdds}=\qty{2811.7}{\mol\per\meter\cubed}$ and $\nu_\text{PNT, \dgdds}=\qty{8435.0}{\mol\per\meter\cubed}$

        Thus, comparisons with experimentally estimated crosslink densities were not made in the main text.
        The estimations calculated using \gls{ant} match pretty well the crosslink densities calculated by not counting elastically effective chains.
        These crosslink densities were obtained by simply counting the number of amines in \gls{afd} or \gls{dds} that had fully reacted.
        The crosslink density values calculated for \qty{100}{\percent} conversion are \qty{2430.2}{\mole\per\meter\cubed} and \qty{2476.7}{\mole\per\meter\cubed}.
        However, since those crosslink densities were calculated with a wrong approximation, not considering elastically effective chains and do not match the ideal network calculations, they were not used in the main text.

    \subsection{Skewness-Voxel}
        \label{si:dispersion}

\begin{figure}[H]
            \centering
            \includegraphics{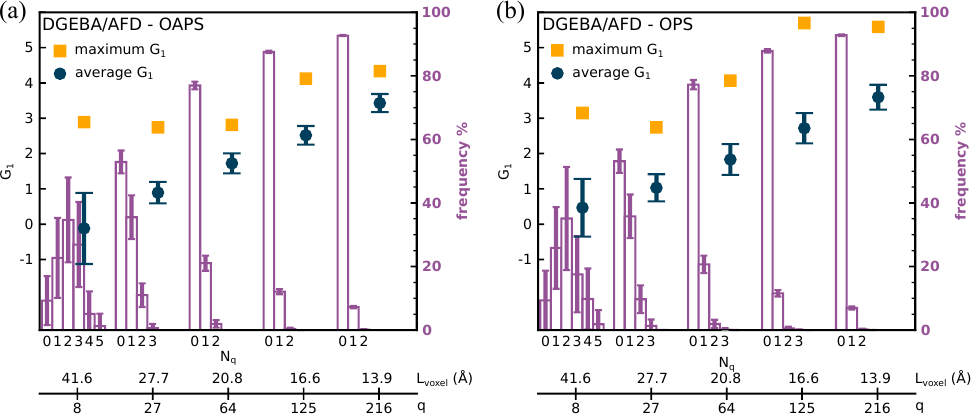}
            \caption{
                Skewness $G_\text{1}$ maxima and averages and Nq distributions as a function of the number of voxels for
                (a) \dgafdoaps and
                (b) \dgafdops.
                Error bars standard deviations over time, the three replicates and temperatures.
            }
            \label{fig:skew_si}
        \end{figure}

        \Cref{fig:skew_si} shows the average and maximum skewness values for calculated for different number of voxels.
        The length of the voxels is also noted.
        On the second axis, the $Nq$ distribution is shown, describing the count frequency of \gls{poss} nanofillers.
        Thus, we chose to use \num{27} voxels (\num{3} per dimension) since it gives the best compromise between average and maximum $G_\text{1}$ and showcases the $Nq$ distribution matching best other literature \cite{Karnezis1998}.

    \subsection{Radial Distribution Function}
        \label{si:rdf}

\begin{figure}[H]
            \centering
            \includegraphics{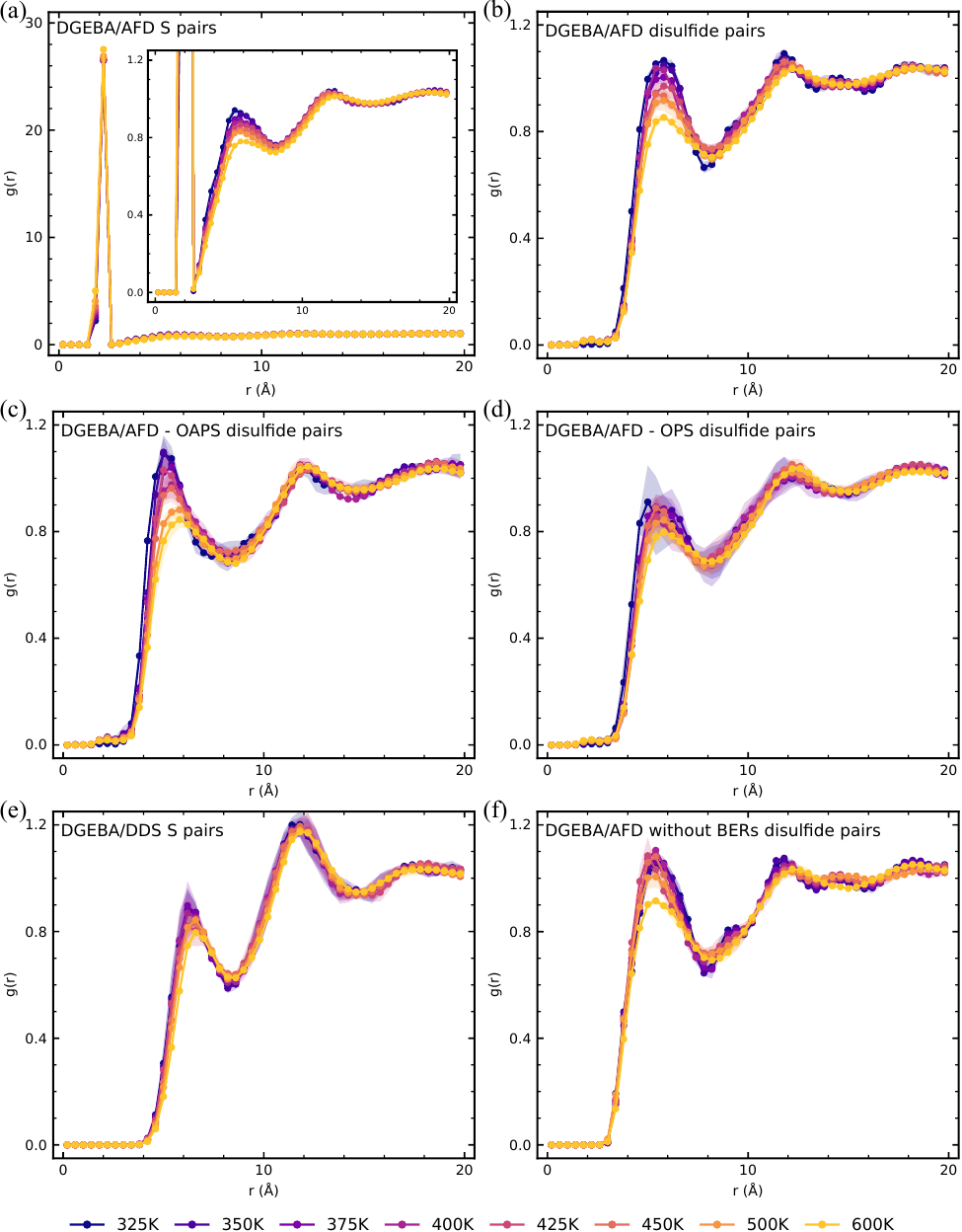}
            \caption{\Glsxtrlong{rdf} $g(r)$ curves for different temperatures between
                    (a) sulfur atoms of \dgafd,
                    (b) center of masses of disulfide bonds in \dgafd,
                    (c) center of masses of disulfide bonds in \dgafdoaps,
                    (d) center of masses of disulfide bonds in \dgafdops,
                    (e) sulfur atoms in \dgdds and
                    (f) center of masses of disulfide bonds in \dgafd while bond exchanges were disabled.
                Shaded regions are standard deviations over the three replicates.
            }
            \label{fig:rdf_si}
        \end{figure}

        \gls{rdf} curves for all systems and all temperatures are shown in \cref{fig:rdf_si}.
        \Cref{fig:rdf_si}a shows the \gls{rdf} curves of \dgafd using sulfur atoms to calculate the pair distances.
        The first peak, centered around \qty{2.16}{\angstrom}, corresponds to the disulfide bond length.
        In the inset zoom, the two smaller peaks show the inter-monomer distances matching the ones in \cref{fig:rdf_si}b (thus also \cref{fig:structure}e), whose \gls{rdf} curves were calculated using the center of masses of disulfide bonds.
        The \gls{rdf} curves of \dgafd without \glspl{ber} enabled (\cref{fig:rdf_si}f) shows a similar behavior to the \gls{rdf} curves with \glspl{ber} enabled (\cref{fig:rdf_si}b).
        Thus, we confirm that the decrease in the temperature effect observed for \dgdds (\cref{fig:rdf_si}e) is not related to its thermosetting nature.

    \subsection{Glass Transition Temperature}
        \label{si:tg}

\begin{figure}[H]
            \centering
            \includegraphics{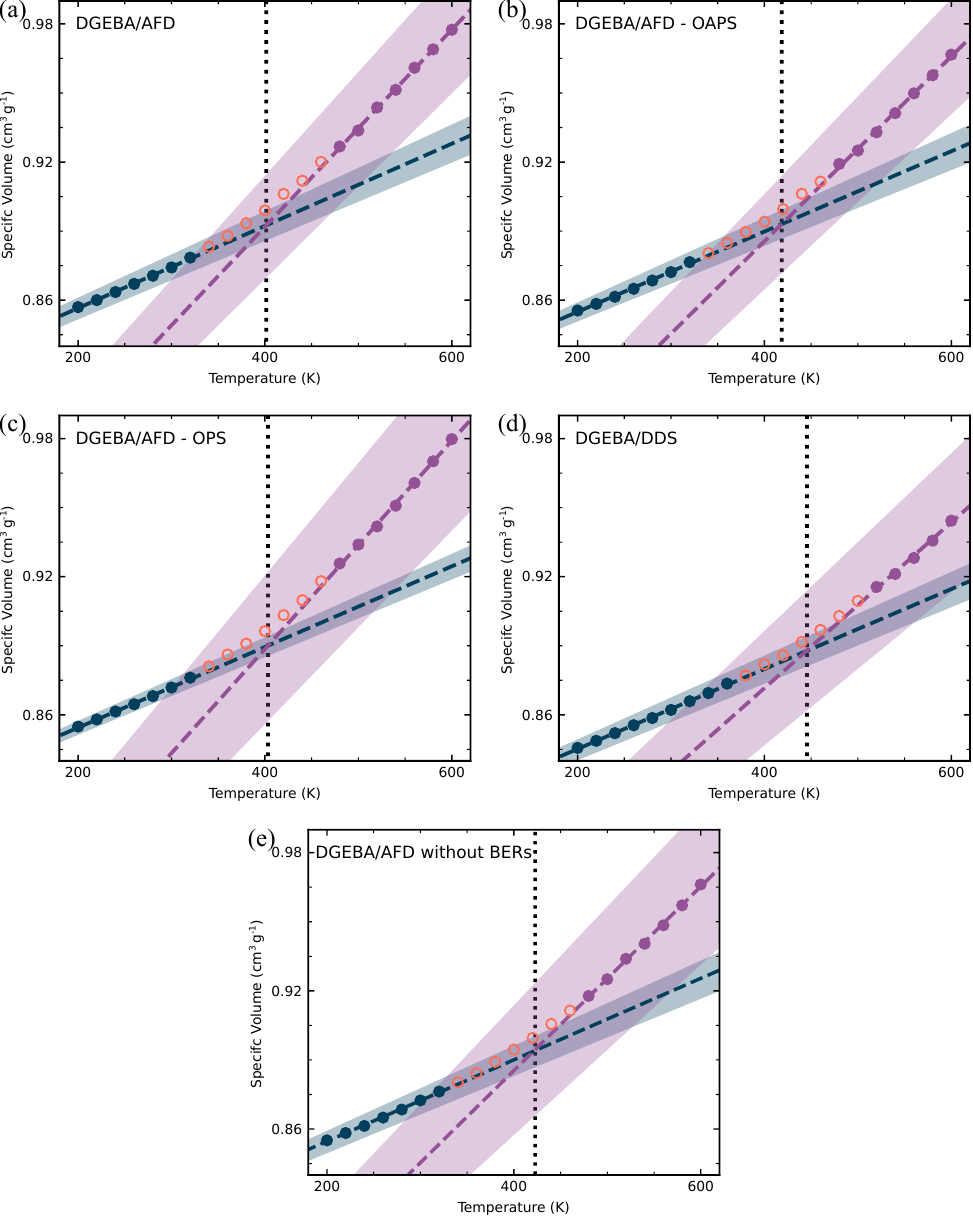}
            \caption{Dilatometry-like curves for
                (a) \dgafd,
                (b) \dgafdoaps,
                (c) \dgafdops and
                (d) \dgdds.
                The black dotted line is the averaged calculated \gls{tg}, the blue and purple data points correspond to the identified glassy and rubbery regimes, respectively.
                The dashed lines are the linear fits of their associated regimes, with shaded regions representing the standard error of the linear fits.
            }
            \label{fig:tg_dilato}
        \end{figure}

        The error on \gls{tg} was calculated as the standard deviation over the three replicates.
        This value, however, does not represent the propagated error of the intersection of the two linear regressions, as can be surmised by the error bands overlap in \cref{fig:tg_dilato}a-d.
        However, we do not believe these propagated errors are commonly used throughout the literature to describe \gls{tg}.

    \subsection{Fractional Free Volume}
        \label{si:ffv}

        The experimental \cite{Jeffrey1994} and simulation \cite{Zhang2018} literature references for \dgdds were fitted using \cite{Jones2025}
        \begin{equation}
            \text{FFV} = \text{FFV}_\text{g} + \text{CTE}_\text{free}(T - T_\text{g})
        \end{equation}
        where $\text{FFV}_\text{g}$ is the \gls{ffv} value at \gls{tg} and $\text{CTE}_\text{free}$ is the coefficient of thermal expansion for the free volume fraction.
        In our fit, $T-T_\text{tg}$ was used as the $x$ axis to make this equation fully linear.
        The obtained fitting parameters are shown in \cref{tab:ffv-fit} for both the literature references and the studied systems.
        Their \gls{ffv} values were then normalized by the obtained $\text{FFV}_\text{g}$ parameter.

        \begin{table}[H]
            \begin{center}
            \begin{tabular}{c c c c c}
                \hline
                System                     & $T_\text{g}$ & $\text{FFV}_\text{g}$ & $\text{CTE}_\text{free}$ & $R^2$ \\
                \hline
                \dgafd                     & -            & 16.86$\pm$0.16        & 43.3$\pm$3.3    & 0.98 \\
                \dgafdoaps                 & -            & 17.28$\pm$0.09        & 41.7$\pm$1.6    & 1.00 \\
                \dgafdops                  & -            & 17.03$\pm$0.03        & 42.7$\pm$0.6    & 1.00 \\
                \dgdds                     & -            & 16.36$\pm$0.04        & 38.4$\pm$0.6    & 1.00 \\
                \dgafd without \glspl{ber} & -            & 16.65$\pm$0.05        & 40.9$\pm$0.9    & 1.00 \\
                \textcite{Jeffrey1994}     &     490      & 16.86$\pm$0.16        & 43.3$\pm$3.3    & 0.98 \\
                \textcite{Zhang2018}       &     467      & 16.33$\pm$0.18        & 38.1$\pm$2.5    & 0.99 \\
                \hline
            \end{tabular}
            \end{center}
            \caption{
                Fitting parameters for prediction of the \gls{ffv} at \gls{tg}.
                The \gls{tg} values used for the studied systems are the ones reported in \cref{tab:tg}.
                }
            \label{tab:ffv-fit}
        \end{table}

\begin{figure}[H]
            \centering
            \includegraphics{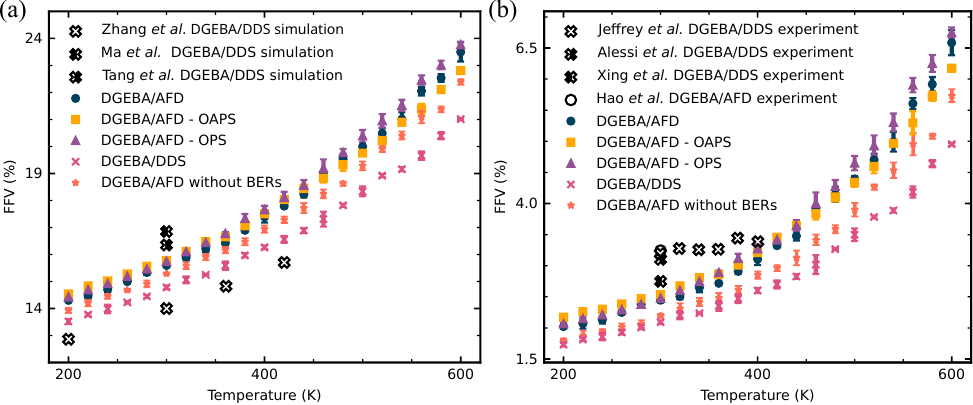}
            \caption{Absolute \gls{ffv} values calculated using
                (a) a voxel and probe size of \qty{0.10}{\angstrom} and \qty{0.11}{\angstrom} and
                (b) a voxel and probe size of \qty{0.25}{\angstrom} and \qty{1.06}{\angstrom}.
                Error bars are standard deviations over the three replicates.
            }
            \label{fig:ffv-abs}
        \end{figure}

        The absolute \gls{ffv} values are reported in \cref{fig:ffv-abs}.
        \Cref{fig:ffv-abs}a shows the \gls{ffv} for our chosen voxel and probe size, \qty{0.10}{\angstrom} and \qty{0.11}{\angstrom}, respectively.
        The values reported for \dgdds here match well the simulation literature \cite{Zhang2018,Ma2022,Tang2026}.
        \Cref{fig:ffv-abs}b shows the \gls{ffv} for a voxel and probe size of \qty{0.25}{\angstrom} and \qty{1.06}{\angstrom}, respectively.
        This was realized in order to probe the systems similarly to a \gls{pals} experiment.
        The \gls{ffv} values from the \gls{pals} literature were calculated using \cite{Wang1990}
        \begin{equation}
            \text{FFV} = C I_3 \frac{4}{3} \pi r^3
        \end{equation}
        where $C$ is a calibration constant usually equal to \qty{1.8}{\per\angstrom\cubed} for epoxies \cite{Wang1990}, $I_3$ is the relative intensity of the long-lived components and $r$ is the radius of spherical free volume holes.
        Although our \gls{ffv} values for \dgdds are somewhat close to the reported experimental literature \cite{Jeffrey1994,Alessi2015}, we would expect our \gls{ffv} values to be higher than experiments.
        Indeed, our density being underestimated should result in a higher \gls{ffv}.
        However, this calibration constant was not initially developed for \dgdds and introduce significant errors as to the absolute values of \gls{ffv} from the \gls{pals} literature.

        Thus, comparing absolute \gls{ffv} values with both the experimental and simulation literature is impossible.
        All the more, comparing absolute \gls{ffv} values with the \gls{pals} literature does not make a fair comparison.
        Finally, tendencies between the studied systems are highlighted more clearly with the normalized \gls{ffv} shown in \cref{fig:thermomechanical}c.
        The similarity of all systems at low temperature is much less evident with \dgdds being significantly lower.
        The dissimilarity of \dgafdoaps with the other vitrimer systems is also harder to notice here since its initial \gls{ffv} is higher.

    \subsection{Cumulative Number of BERs}
        \label{si:cum_ber}

\begin{figure}[H]
            \centering
            \includegraphics{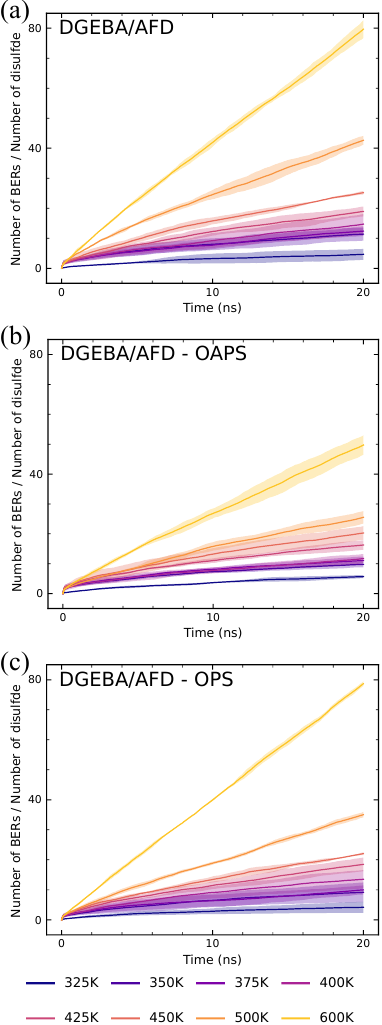}
            \caption{
                Cumulative relative number of \glspl{ber} as a function of time at different temperatures for
                (a) \dgafd,
                (b) \dgafdoaps and
                (c) \dgafdops.
                Shaded regions are standard deviations over the three replicates.
            }
            \label{fig:ber_vs_time}
        \end{figure}

        \Cref{fig:ber_vs_time} shows the cumulative number of \gls{ber} events for all systems and temperatures as a function of time.
        The total number of \gls{ber} events reported in \cref{fig:dynamics}a corresponds to the cumulative number of \glspl{ber} at \qty{20}{\nano\second}.

    \subsection{Bond Number Autocorrelation Function}
        \label{si:csw}

        The \glsxtrlong{csw} \gls{csw} (\cref{eq:bond_ac}) was implemented computationally by
        \begin{equation}
            C_{sw} (t) = \frac{|B(t) \cap B(t_0)|} {N_b}
        \end{equation}
        where $B(t)$ is the list of dynamic bonds present at time $t$ and $N_b(t_0)$ the number of dynamic bonds present at $t_0$.
        $B(t) \cap B(t_0)$ is the intersection between the list of dynamic bonds present at time $t$ and $t_0$, and the vertical bars represents its cardinality, or size.
        Once a dynamic bond is broken, it is removed from $B(t_0)$ in order to create a continuous \glsxtrlong{csw}.

\begin{figure}[H]
            \centering
            \includegraphics{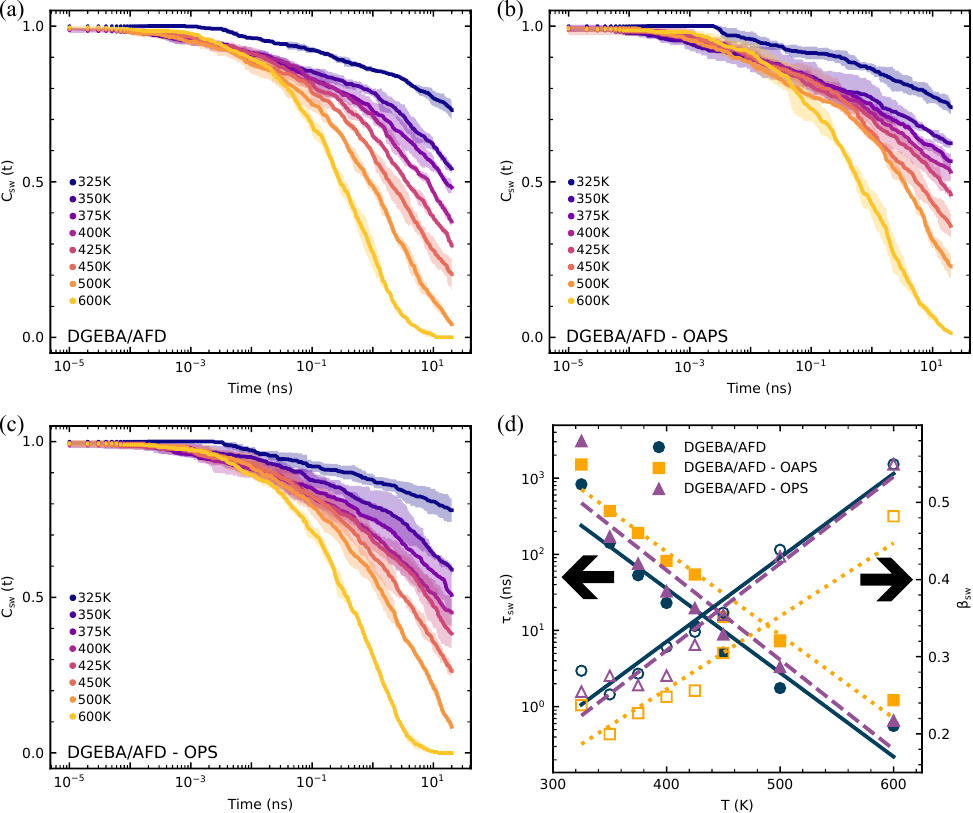}
            \caption{\Glsxtrlong{csw} \gls{csw} as a function of time at different temperatures for
                (a) \dgafd,
                (b) \dgafdoaps and
                (c) \dgafdops.
                (d) Parameters of the \gls{kww} fits.
                    The closed markers correspond to $\tau_\textit{sw}$ and the open markers to $\beta_\text{sw}$.
                    The lines were added to help with visibility but do not carry meaning.
                Shaded regions are standard deviations over the three replicates.
            }
            \label{fig:csw}
        \end{figure}

        \Cref{fig:csw}a-c shows the \gls{csw} curves for all systems.
        The fitting parameters of the \gls{kww} fits are shown in \cref{fig:csw}d and are given in \namecrefs{tab:csw_tau} \ref{tab:csw_tau} and \ref{tab:csw_beta}.

    \subsection{Mean Square Displacements}
        \label{si:msd}

\begin{figure}[H]
            \centering
            \includegraphics{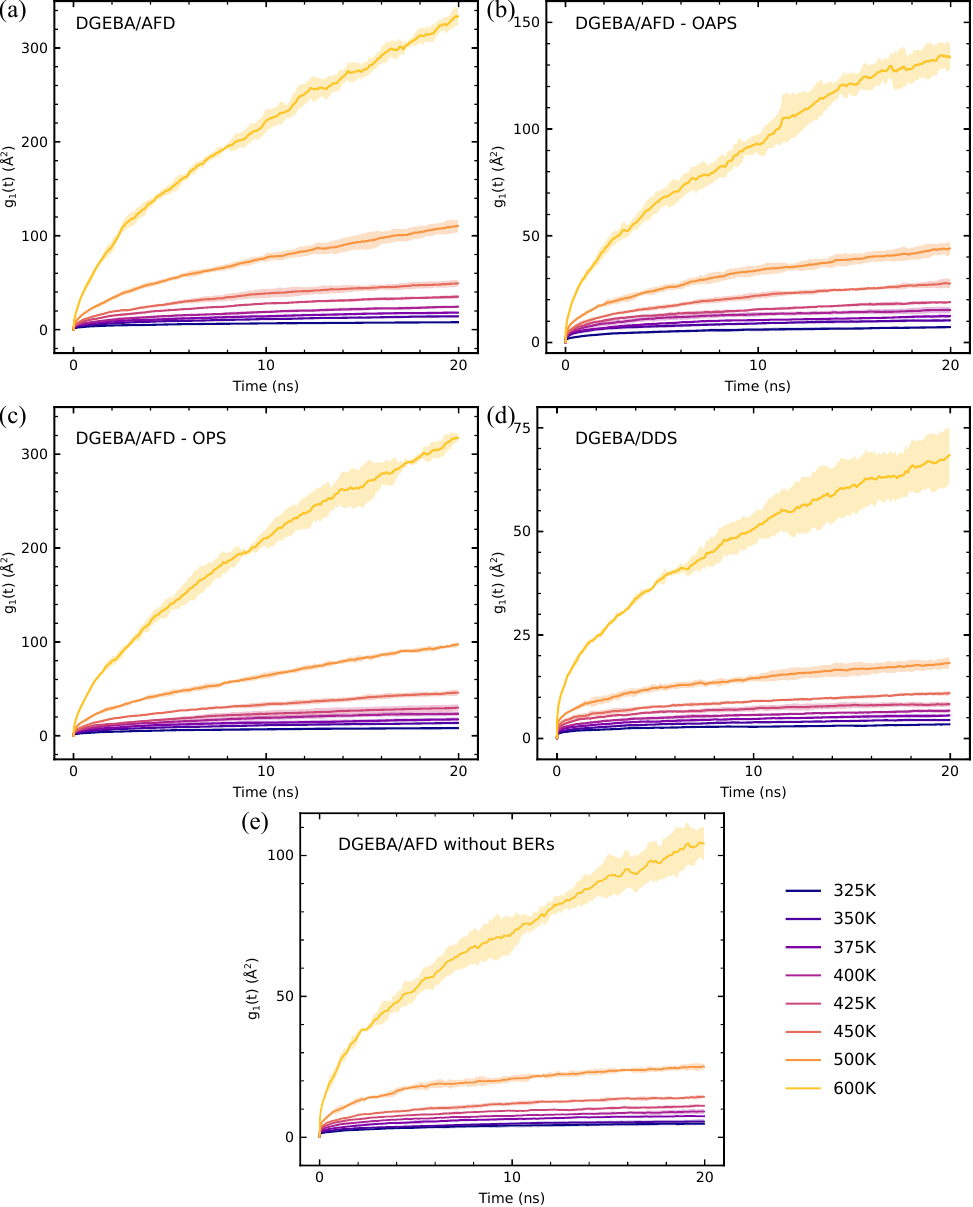}
            \caption{
                \Glsxtrlong{msd} $g_1 (t)$ for all atoms for
                (a) \dgafd,
                (b) \dgafdoaps,
                (c) \dgafdops,
                (d) \dgdds and
                (e) \dgafd with \glspl{ber} disabled.
                Shaded regions are standard deviations over the three replicates.
            }
            \label{fig:msd}
        \end{figure}

\begin{figure}[H]
            \centering
            \includegraphics{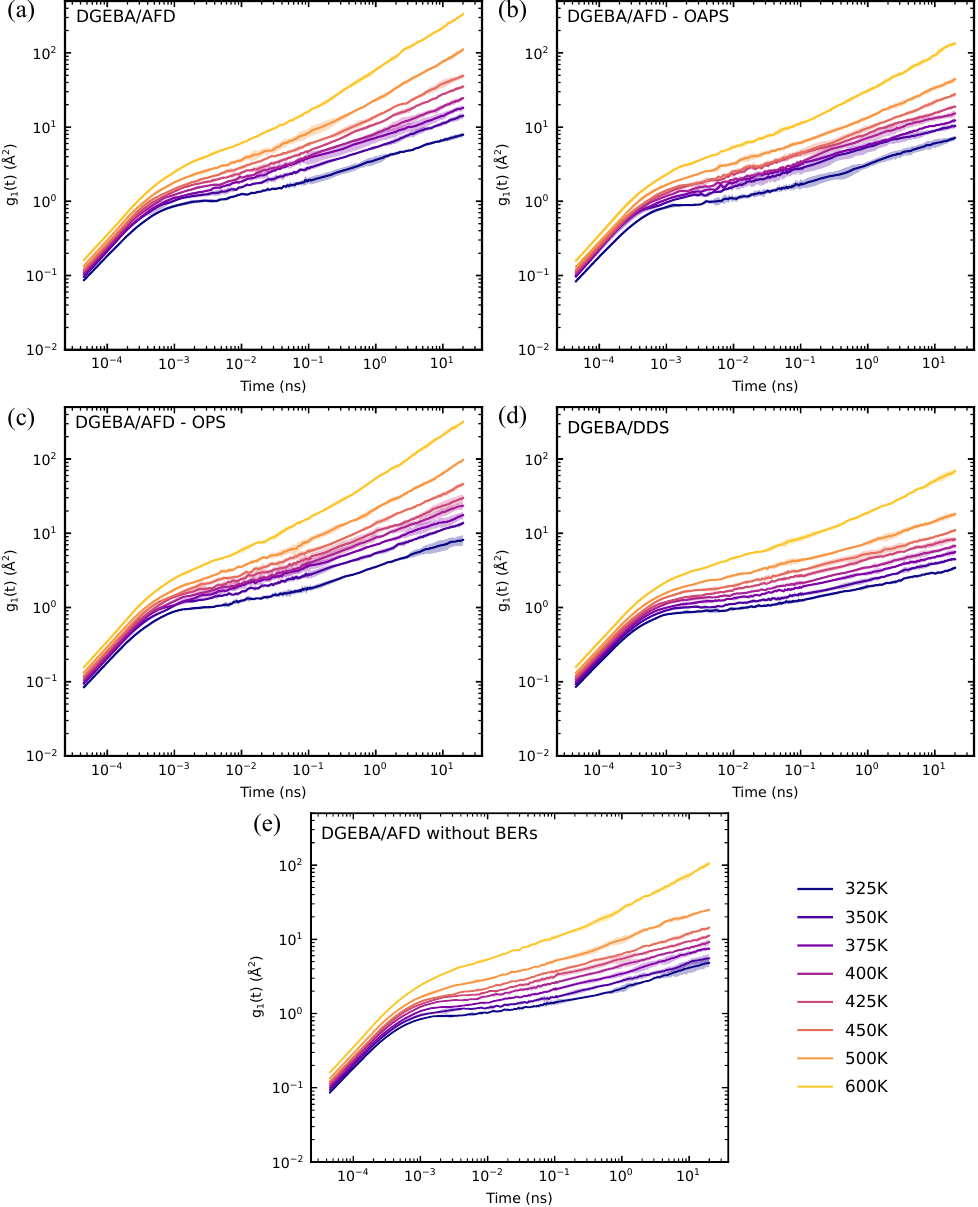}
            \caption{
                \Glsxtrlong{msd} $g_1 (t)$ for all atoms for
                (a) \dgafd,
                (b) \dgafdoaps,
                (c) \dgafdops,
                (d) \dgdds and
                (e) \dgafd with \glspl{ber} disabled.
                Shaded regions are standard deviations over the three replicates.
            }
            \label{fig:msd-log}
        \end{figure}

        \Cref{fig:msd} shows the \gls{msd} curves for all systems at all temperatures as a function of time.
        \Cref{fig:msd-log} features the same curves but in log axis.

\begin{figure}[H]
            \centering
            \includegraphics{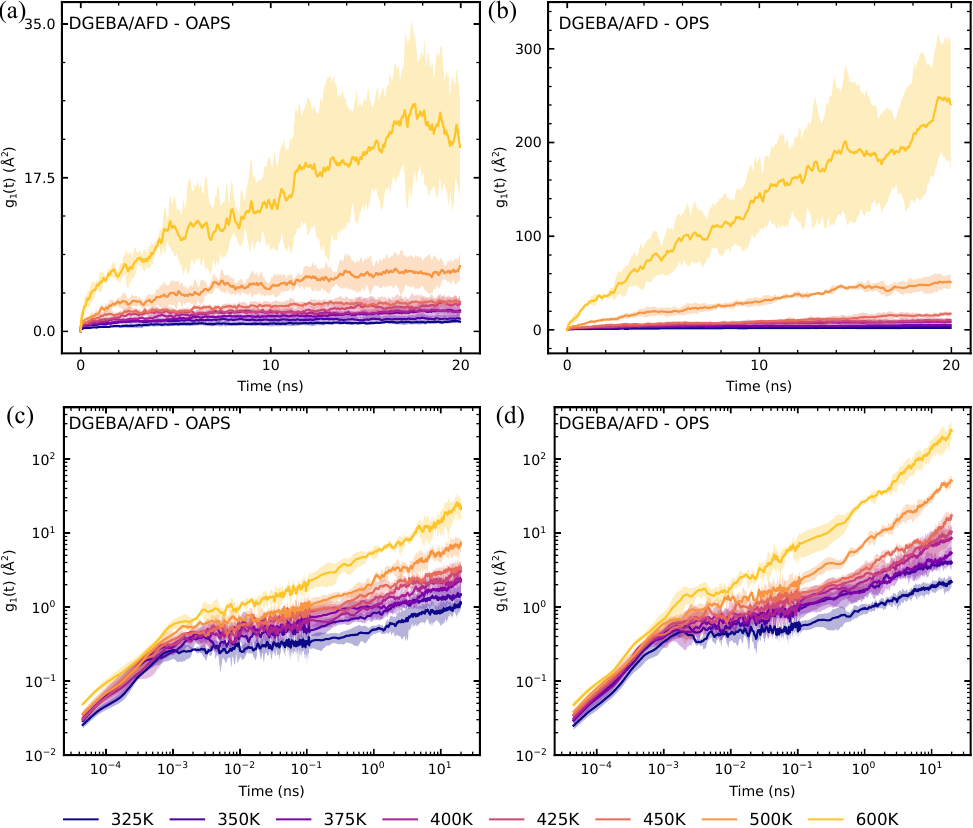}
            \caption{
                \Glsxtrlong{msd} $g_1 (t)$ of the center of mass of \gls{poss} cages for
                (a), (c) \dgafdoaps and
                (b), (d) \dgafdops.
                Shaded regions are standard deviations over the three replicates.
            }
            \label{fig:msd-poss}
        \end{figure}

        \Cref{fig:msd-poss} compares the \gls{msd} curves of the nanocomposite systems while considering only the displacement of \gls{poss} cages.
        The mobility of \gls{poss} cages in \dgafdoaps systems is significantly lower than the \gls{msd} of all atoms (\cref{fig:msd}).
        On the other hand, the \gls{msd} of \gls{poss} cages in \dgafdops is not reduced compared to the \gls{msd} of all atoms.
        This suggests that the grafted nanofillers are reducing significantly the mobility of the vitrimer matrix while the ungrafted ones do not show a significant impact.
        The cage effect is also much more pronounced for \dgafdoaps (\cref{fig:msd-poss}c), which is reasonable considering it is grafted to the network.

    \subsection{Diffusion}
        \label{si:diffusion}

        Self-diffusion coefficients were calculated using \cite{Maginn2018}
        \begin{equation}
            D = \frac{1}{6} \lim_{t\rightarrow\infty} \frac{d}{dt} g_\text{1}(t)
        \end{equation}
        where $\lim_{t\rightarrow\infty} \frac{d}{dt} g_\text{1}(t)$ is the slope of the \gls{msd} curve at long times (in the diffusive regimes).
        The slope was calculated over the last \qty{5}{\nano\second} of simulation.

\begin{figure}[H]
            \centering
            \includegraphics{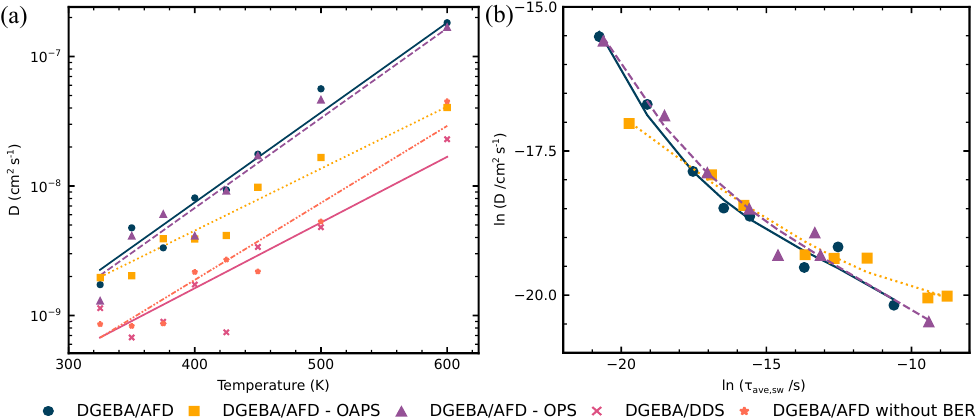}
            \caption{Diffusion coefficients for all systems as a function of
                (a) temperature,
                (b) average \gls{ber} lifetime.
                The lines were added to help with visibility but do not carry meaning.
            }
            \label{fig:diffusion}
        \end{figure}

        \Cref{fig:diffusion}a shows the self-diffusion coefficients for all temperatures.
        The vitrimer systems follow the same trend as the thermoset ones although with a higher diffusion.
        Thus, we imply that the motion of our vitrimeric systems is more like that of an accelerated thermoset than that of liquids.
        \Cref{fig:diffusion}b shows the self-diffusion coefficients of all vitrimer systems as a function of \gls{ber} lifetime for vitrimer systems.
        All systems seem to collapse into one curve.
        This would suggest that the self-diffusion mechanism is the same between those systems despite the presence of grafted or ungrafted nanofillers.
        Diffusion coefficients are also given in \cref{tab:diff}.

    \subsection{Segments}
        \label{si:segments}

        \begin{figure}[H]
            \centering
            \includegraphics{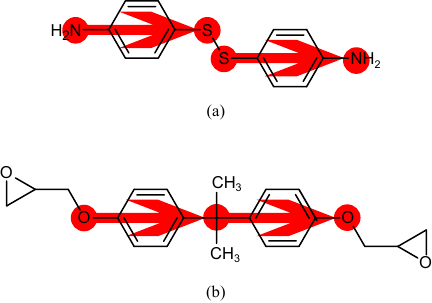}
            \caption{
                Definition for the segments used in the computation of \gls{p1}.
            }
            \label{fig:segments}
        \end{figure}

    \subsection{Segment Autocorrelation Function}
            \label{si:p1}

\begin{figure}[H]
                \centering
                \includegraphics{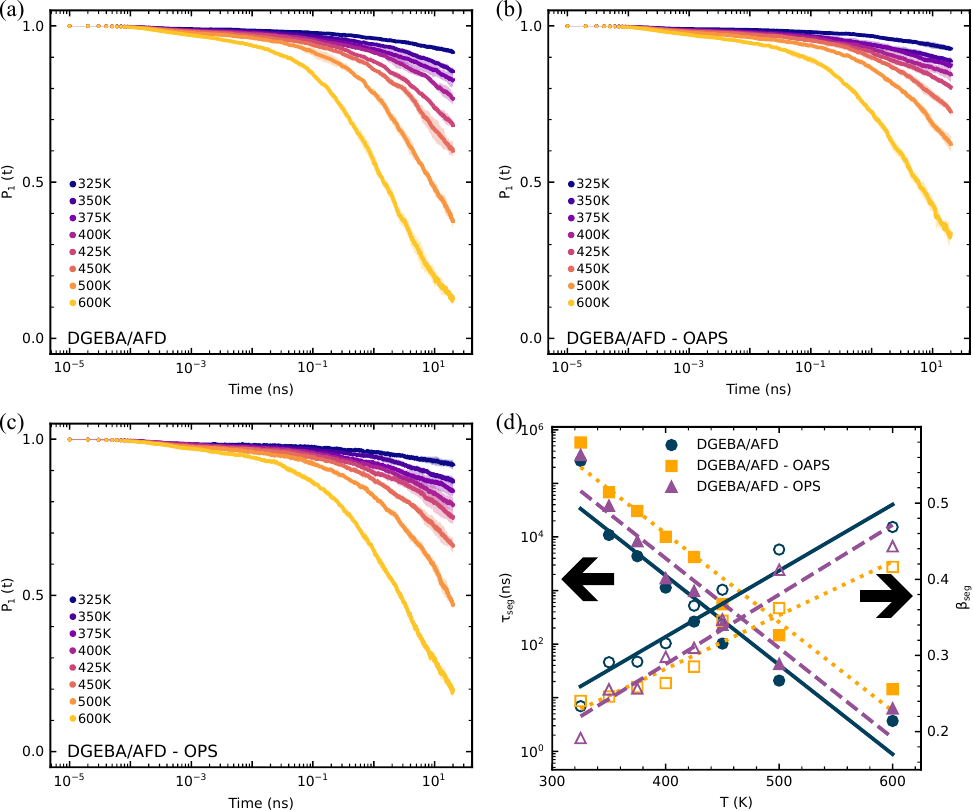}
                \caption{\glsxtrlong{p1} \gls{p1} as a function of time at different temperatures for
                    (a) \dgafd,
                    (b) \dgafdoaps and
                    (c) \dgafdops.
                    (d) Parameters of the \gls{kww} fits.
                        The closed markers correspond to $\tau_\textit{seg}$ and the open markers to $\beta_\text{seg}$.
                        The lines were added to help with visibility but do not carry meaning.
                    Shaded regions are standard deviations over the three replicates.
                }
                \label{fig:p1}
            \end{figure}

            \Cref{fig:p1}a-c shows the \gls{p1} curves for all systems.
            The fitting parameters of the \gls{kww} fits are shown in \cref{fig:p1}d and are given in \namecrefs{tab:p1_tau} \ref{tab:p1_tau} and \ref{tab:p1_beta}.

\afterpage{
\clearpage
\begin{landscape}

\section{Data from figures}
    \label{si:data}

    \begin{table} [H]
        \begin{center}
        \begin{tabular}{c c c c c}
            \hline
            System name & $\nu_{\alpha=90\%}$ (\unit{\mole\per\meter\cubed}) & $\nu_{\alpha=100\%}$ (\unit{\mole\per\meter\cubed}) & $\nu_{ideal,\rho_{sim}}$ (\unit{\mole\per\meter\cubed}) & $\nu_{ideal,\rho_{exp}}$ (\unit{\mole\per\meter\cubed})\\
            \hline
            \dgafd      & 3106.7$\pm$15.2 & 3645.3 & 3616.8 & 3938.8 ($\rho_{exp}=\qty{1.22}{\gram\per\cm\cubed}$\cite{Azcune2021})\\
            \dgafdoaps  & 3847.5$\pm$13.7 & 4421.7 & 4030.8 & 4386.8\\
            \dgafdops   & 2939.7$\pm$0.8  & 3467.0 & 3307.0 & 3581.5\\
            \dgdds      & 3161.5$\pm$6.3  & 3715.0 & 3732.5 & 4003.4 ($\rho_{exp}=\qty{1.24}{\gram\per\cm\cubed}$\cite{Min1993,Zhao2024a})\\
            \hline
        \end{tabular}
        \end{center}
        \caption{Crosslink densities reported in \cref{fig:structure}a.}
        \label{tab:curing}
    \end{table}

    \begin{table} [H]
        \begin{center}
        \begin{tabular}{c c c c c}
            \hline
                        & \multicolumn{4}{c}{Density (\unit{\gram\per\centi\meter\cubed})} \\
            System name & Results & Experimental lit. & Simulation lit. & Estimations \\
            \hline
            \dgafd      & 1.120$\pm$0.002    & 1.22\cite{Azcune2021}  & -                     & -\\
            at T=1K     & 1.170$\pm$0.002    & -                      & 1.18\cite{Singh2020}  & -\\
            \dgafdoaps  & 1.132$\pm$0.002    & -                      & -                     & 1.138 \\
            \dgafdops   & 1.134$\pm$0.002    & -                      & -                     & 1.131 \\
            \dgdds      & 1.156$\pm$0.003    & 1.23\cite{Min1993}, 1.23\cite{Tucker2010}, 1.24\cite{Zhao2024a} & 1.10\cite{Zhao2024a}, 1.18\cite{Ma2022}, 1.19\cite{Tucker2010}, 1.19\cite{Zhang2018} & - \\
            \hline
        \end{tabular}
        \end{center}
        \caption{Densities reported in \cref{fig:structure}b.}
        \label{tab:densities}
    \end{table}

    \begin{table} [H]
        \begin{center}
        \begin{tabular}{c c c c}
            \hline
                        & \multicolumn{3}{c}{\gls{tg} (\unit{\kelvin})} \\
            System name & Results & Experimental lit. & Simulation lit. \\
            \hline
            \multirow{2}{*}{\dgafd} & \multirow{2}{*}{401.4$\pm$4.1} & 403\cite{RuizDeLuzuriaga2016}, 407\cite{RuizDeLuzuriaga2022}, 409\cite{Lorenz2024}, 413\cite{Azcune2021} & \multirow{2}{*}{383\cite{Park2020}, 390\cite{Kuhzadmohammadi2025}} \\
            & &  415\cite{Spini2025}, 438\cite{Tsai2020}, 460\cite{Hao2023} & \\
            \dgafdoaps  & 418.4$\pm$5.2 & -                     & - \\
            \dgafdops   & 403.2$\pm$7.0 & -                     & - \\
            \multirow{3}{*}{\dgdds} & \multirow{3}{*}{445.5$\pm$2.2} & 414\cite{Simpson1995}, 452\cite{Zhang2018}, 458\cite{Zhao2024a}, 461\cite{White2002}, &  438\cite{Livraghi2023}, 465\cite{Zhao2024a}, 467\cite{Zhang2018}, 475\cite{Tucker2010}, \\
            & & 485\cite{Min1993}, 490\cite{Tucker2010}, 490\cite{Jeffrey1994},  496\cite{Xing2018}, & 484\cite{Ma2022} \\
            & & 536\cite{Xue2024} & \\
            \dgafd without \glspl{ber} & 420.8$\pm$5.0 & - & - \\
            \hline
        \end{tabular}
        \end{center}
        \caption{\Gls{tg} values reported in \cref{fig:thermomechanical}b.}
        \label{tab:tg}
    \end{table}

    \begin{table} [H]
        \begin{center}
        \begin{tabular}{c c c c c c c c}
            \hline
                        & \multicolumn{3}{c}{\gls{cte} below \gls{tg} (\qty{e-6}{\degreeCelsius^{-1}})} & \multicolumn{3}{c}{\gls{cte} above \gls{tg} (\qty{e-6}{\degreeCelsius^{-1}})} \\
            System     & Results      & Experimental lit.             & Simulation lit.                & Results       & Experimental lit.               & Simulation lit. \\
            \hline
            \dgafd     & 69.2$\pm$0.6 & 68.6$\pm$9.0\cite{Lorenz2024} & -
                        & 150.2$\pm$1.8 & 143.3$\pm$18.5\cite{Lorenz2024} & - \\
            \dgafdoaps & 66.9$\pm$1.1  & - & -
                        & 141.3$\pm$2.2 & - & - \\
            \dgafdops  & 67.5$\pm$0.8  & - & -
                        & 158.5$\pm$2.1 & - & - \\
            \dgdds     & 67.1$\pm$0.6  & 78.4\cite{Xing2018} & 62.3\cite{Ma2022}
                        & 129.3$\pm$3.7 & 182.4\cite{Xing2018} & 151.6\cite{Ma2022} \\
            \dgafd without \glspl{ber} & 68.2$\pm$0.8 & - & - & 140.5$\pm$2.4 & - & - \\
            \hline
        \end{tabular}
        \end{center}
        \caption{\gls{cte} values reported in \namecrefs{fig:thermomechanical}~\ref{fig:thermomechanical}d and \ref{fig:thermomechanical}e.}
        \label{tab:cte}
    \end{table}

    \begin{table} [H]
        \begin{center}
        \begin{tabular}{c c c c}
            \hline
                        & \multicolumn{3}{c}{Young's modulus (\unit{\mega\pascal})} \\
            System name & Results & Experimental lit. & Simulation lit. \\
            \hline
            \dgafd      & 2744$\pm$189 & 2203.7\cite{Hao2023}, 2600\cite{RuizDeLuzuriaga2016} & 2600\cite{Kuhzadmohammadi2025}, 4500\cite{Singh2020}, 5000\cite{Uyama2026} \\
            \dgafdoaps  & 2959$\pm$218 & - & - \\
            \dgafdops   & 2725$\pm$186 & - & - \\
            \multirow{2}{*}{\dgdds} & \multirow{2}{*}{3112$\pm$220} & 2190\cite{Tucker2010}, 2224\cite{White2002}, 2564\cite{Min1993}, & 3054\cite{Zhao2024a}, 5070\cite{Tucker2010}, 5180\cite{Tang2026}, \\
            & & 2810\cite{Xue2024}, 3038\cite{Zhang2018}, 3115\cite{Zhao2024a} & 5290\cite{Zhang2018}, 5820\cite{Ma2022} \\
            \dgafd without \glspl{ber} & 2832$\pm$189 & - & - \\
            \hline
        \end{tabular}
        \end{center}
        \caption{Young's modulus values reported in \cref{fig:thermomechanical}g.}
        \label{tab:young_modulus}
    \end{table}

    \begin{table} [H]
        \begin{center}
        \begin{tabular}{c c c c c c c}
            \hline
            System & $E_\text{sw}$ (\unit{\kilo\joule\per\mole}) & $\tau_\text{0,sw}$ (\qty{e-15}{\second}) & $R^2_{\text{sw}}$ & $E_\text{seg}$ (\unit{\kilo\joule\per\mole}) & $\tau_\text{0,seg}$ (\qty{e-15}{\second}) & $R^2_{\text{seg}}$ \\
            \hline
            \dgafd     & 53.4$\pm$1.4 & 13.1$\pm$7.0 & 0.93
                        & 68.6$\pm$4.2 & 2.5$\pm$8.3  & 0.91 \\
            \dgafdoaps & 63.7$\pm$4.3 & 2.1$\pm$7.7  & 0.90
                        & 77.9$\pm$1.8 & 5.3$\pm$2.1  & 0.96 \\
            \dgafdops  & 57.5$\pm$1.2 & 9.3$\pm$2.5  & 0.95
                        & 73.4$\pm$3.0 & 3.5$\pm$2.7  & 0.85 \\
            \hline
        \end{tabular}
        \end{center}
        \caption{Fitting parameters of the Arrhenian-like fits reported in \cref{fig:arrh}.}
        \label{tab:arrh_fit}
    \end{table}

    \begin{table} [H]
            \begin{center}
            \begin{tabular}{c c c c c c c c c}
                \hline
                            & \multicolumn{8}{c}{$\tau_\text{sw}$ (\unit{\nano\second})} \\
                System name & \qty{325}{\kelvin} & \qty{350}{\kelvin} & \qty{375}{\kelvin} & \qty{400}{\kelvin} & \qty{425}{\kelvin} & \qty{450}{\kelvin} & \qty{500}{\kelvin} & \qty{600}{\kelvin} \\
                \hline
                \dgafd      & 828.36  & 141.11 & 53.00  & 22.94 & 11.50 & 5.12  & 1.75 & 0.56 \\
                \dgafdoaps  & 1508.01 & 370.73 & 190.21 & 81.59 & 54.20 & 15.06 & 7.40 & 1.21 \\
                \dgafdops   & 3058.67 & 169.73 & 75.30  & 32.58 & 19.57 & 8.89  & 3.32 & 0.66 \\
                \hline
            \end{tabular}
            \end{center}
            \caption{Lifetimes reported in \cref{fig:csw}d.}
            \label{tab:csw_tau}
    \end{table}

    \begin{table} [H]
            \begin{center}
            \begin{tabular}{c c c c c c c c c}
                \hline
                            & \multicolumn{8}{c}{$\beta_\text{sw}$} \\
                System name & \qty{325}{\kelvin} & \qty{350}{\kelvin} & \qty{375}{\kelvin} & \qty{400}{\kelvin} & \qty{425}{\kelvin} & \qty{450}{\kelvin} & \qty{500}{\kelvin} & \qty{600}{\kelvin} \\
                \hline
                \dgafd      & 0.28 & 0.25 & 0.28 & 0.31 & 0.33 & 0.36 & 0.44 & 0.55 \\
                \dgafdoaps  & 0.24 & 0.20 & 0.23 & 0.25 & 0.26 & 0.30 & 0.32 & 0.48 \\
                \dgafdops   & 0.25 & 0.27 & 0.26 & 0.28 & 0.31 & 0.35 & 0.43 & 0.55 \\
                \hline
            \end{tabular}
            \end{center}
            \caption{$\beta$ values reported in \cref{fig:csw}d.}
            \label{tab:csw_beta}
    \end{table}

    \begin{table} [H]
            \begin{center}
            \begin{tabular}{c c c c c c c c c}
                \hline
                                                    & \multicolumn{8}{c}{D (\qty{e-9}{\centi\meter\squared\per\second})} \\
                System name                        & \qty{325}{\kelvin} & \qty{350}{\kelvin} & \qty{375}{\kelvin} & \qty{400}{\kelvin} & \qty{425}{\kelvin} & \qty{450}{\kelvin} & \qty{500}{\kelvin} & \qty{600}{\kelvin} \\
                \hline
                \dgafd                             & 1.73 & 4.76 & 3.33 & 8.09 & 9.32 & 17.62 & 56.35 & 182.43 \\
                \dgafdoaps                         & 1.96 & 2.02 & 3.91 & 3.90 & 4.15 & 9.79  & 16.66 & 40.44 \\
                \dgafdops                          & 1.29 & 4.11 & 6.01 & 4.11 & 9.16 & 17.13 & 46.20 & 168.51 \\
                \dgdds                             & 1.14 & 0.68 & 0.90 & 1.73 & 0.74 & 3.38  & 4.80  & 23.00 \\
                \dgafd without \glspl{ber} & 0.86 & 0.83 & 0.87 & 2.17 & 2.70 & 2.19  & 5.32  & 45.08 \\
                \hline
            \end{tabular}
            \end{center}
            \caption{Diffusion coefficients shown in \cref{fig:diffusion}a.}
            \label{tab:diff}
    \end{table}

    \begin{table} [H]
            \begin{center}
            \begin{tabular}{c c c c c c c c c}
                \hline
                            & \multicolumn{8}{c}{$\tau_\text{seg}$ (\unit{\nano\second})} \\
                System name & \qty{325}{\kelvin} & \qty{350}{\kelvin} & \qty{375}{\kelvin} & \qty{400}{\kelvin} & \qty{425}{\kelvin} & \qty{450}{\kelvin} & \qty{500}{\kelvin} & \qty{600}{\kelvin} \\
                \hline
                \dgafd      & 263962.62 & 10897.24 & 4370.39  & 1132.12  & 263.22  & 102.22 & 20.85  & 3.68  \\
                \dgafdoaps  & 580863.46 & 68343.93 & 30427.63 & 10053.94 & 4224.43 & 558.05 & 145.86 & 14.39 \\
                \dgafdops   & 338582.30 & 38078.81 & 8349.94  & 1693.68  & 978.74  & 229.69 & 42.44  & 6.29  \\
                \hline
            \end{tabular}
            \end{center}
            \caption{Lifetimes shown in \cref{fig:p1}d.}
            \label{tab:p1_tau}
    \end{table}

    \begin{table} [H]
            \begin{center}
            \begin{tabular}{c c c c c c c c c}
                \hline
                            & \multicolumn{8}{c}{$\beta_\text{seg}$} \\
                System name & \qty{325}{\kelvin} & \qty{350}{\kelvin} & \qty{375}{\kelvin} & \qty{400}{\kelvin} & \qty{425}{\kelvin} & \qty{450}{\kelvin} & \qty{500}{\kelvin} & \qty{600}{\kelvin} \\
                \hline
                \dgafd      & 0.23 & 0.29 & 0.29 & 0.32 & 0.36 & 0.39 & 0.44 & 0.47 \\
                \dgafdoaps  & 0.24 & 0.25 & 0.26 & 0.26 & 0.29 & 0.34 & 0.36 & 0.42 \\
                \dgafdops   & 0.19 & 0.25 & 0.26 & 0.30 & 0.01 & 0.35 & 0.41 & 0.44 \\
                \hline
            \end{tabular}
            \end{center}
            \caption{$\beta$ values shown in \cref{fig:p1}d.}
            \label{tab:p1_beta}
    \end{table}

\end{landscape}
}
\clearpage

\end{document}